\documentclass[
  notitlepage,
  twocolumn,
  preprintnumbers,
  longbibliography,
  superscriptaddress,
  aps,
  prb,
  amsmath,
  amssymb,
]{revtex4-2}
\usepackage{tikz}
\usepackage{bm}
\usetikzlibrary{arrows.meta,positioning,calc}
\usepackage{listings}
\usepackage{xcolor}
\definecolor{codebg}{HTML}{F7F7F7}
\definecolor{codeframe}{HTML}{DDDDDD}
\definecolor{pykw}{HTML}{0000AA}
\definecolor{pybuilt}{HTML}{008000}
\definecolor{pystring}{HTML}{BA2121}
\definecolor{pydoc}{HTML}{408040}
\definecolor{pylinen}{HTML}{AAAAAA}

\lstdefinestyle{mintedpy}{
  language=Python,
  backgroundcolor=\color{codebg},
  frame=single,
  rulecolor=\color{codeframe},
  framerule=0.4pt,
  basicstyle=\ttfamily\small,
  keywordstyle=\color{pykw}\bfseries,
  commentstyle=\color{pydoc}\itshape,
  stringstyle=\color{pystring},
  showstringspaces=false,
  tabsize=4,
  breaklines=true,
  numbers=left,
  numberstyle=\tiny\color{pylinen},
  numbersep=8pt,
  mathescape=true,
  aboveskip=0.7\baselineskip,
  belowskip=0.7\baselineskip,
}

\lstdefinestyle{mintedpy-doc}{
  style=mintedpy,
  moredelim=**[is][\color{pydoc}\itshape]{"""}{"""},
}

\usepackage{graphicx}
\usepackage{multirow}
\usepackage{CJKutf8}

\usepackage[margin=1in]{geometry}

\usepackage{booktabs}
\usepackage{physics}
\usepackage{ifthen}
\usepackage{braket}
\usepackage[normalem]{ulem}

\usepackage{amsmath}
\usepackage{amsthm, amssymb}
\usepackage{slashed}
\usepackage{graphicx}
\usepackage{xcolor}
\usepackage{bm}
\usepackage[
  pdfpagelabels,
  plainpages=false,
  bookmarks=true,
  colorlinks=true,
  linkcolor=red,
  urlcolor=blue,
  citecolor=blue
]{hyperref}
\usepackage{dsfont}
\usepackage{changepage}
\usepackage{array}
\newcolumntype{M}{>{\hbox to 3.3em\bgroup\hss}c<{\hss\egroup}}
\usepackage{bbm}
\usepackage[cal=boondox]{mathalpha}

\renewcommand{\vec}[1]{\bm{\mathbf{#1}}}
\newcommand{\Z}{\mathbb{Z}}

\newcommand{\loc}{\text{loc}}

\renewcommand{\O}{\mathcal{O}}

\newcommand{\W}{\mathbb{W}}
\renewcommand{\H}{\mathcal{H}}
\newcommand{\code}{\texttt}
\newcommand{\chol}{\texttt{Cholesky }}
\newcommand{\jj}{$J_1$-$J_2$ }

\begin{document}
\title{GPU Infrastructure for Variational Monte Carlo of Tensor Network States}

\author{Jia-Lin Chen}
\affiliation{Institute of Physics, Chinese Academy of Sciences, Beijing 100190, China}
\affiliation{School of Physical Sciences, University of Chinese Academy of Sciences, Beijing 100049, China.}

\author{Jiahang Hu}
\affiliation{Institute of Physics, Chinese Academy of Sciences, Beijing 100190, China}
\affiliation{School of Physical Sciences, University of Chinese Academy of Sciences, Beijing 100049, China.}

\author{Jiajun Yu}
\affiliation{Institute of Physics, Chinese Academy of Sciences, Beijing 100190, China}
\affiliation{School of Physical Sciences, University of Chinese Academy of Sciences, Beijing 100049, China.}

\author{Tao Xiang}
\email{txiang@iphy.ac.cn}
\affiliation{Institute of Physics, Chinese Academy of Sciences, Beijing 100190, China}
\affiliation{School of Physical Sciences, University of Chinese Academy of Sciences, Beijing 100049, China.}

\author{Yantao Wu}
\email{yantaow@iphy.ac.cn}
\affiliation{Institute of Physics, Chinese Academy of Sciences, Beijing 100190, China}

\date{\today}
\begin{abstract}
We develop a set of Python-level programming practices that substantially improve the GPU efficiency of variational Monte Carlo (VMC) calculations for tensor network states (TNS).
We further show how AI agents can assist in translating and optimizing these implementations in CUDA \texttt{C++}.
Compared with previously reported calculations, the resulting implementations reduce the wall time per update by factors of 8.8 and 8.1 for the ground-state optimization of an $8\times8$ Hofstadter Hubbard model and the real-time dynamics of a $12\times12$ bosonic fractional Chern insulator, respectively.
As a further benchmark, we apply the workflow to the spin-$\frac{1}{2}$ \jj Heisenberg model with $J_2/J_1=0.5$ and open boundaries on $8\times8$ and $16\times16$ lattices.
Our work extends the practical applicability of tensor-network VMC to strongly correlated lattice systems.
\end{abstract}
\maketitle

\section{Introduction}
\label{sec:introduction}
Tensor-network states (TNS) \cite{verstraete2008mpspeps,orus2014practical,cirac2021mpspeps,xiang2023tensor} provide a structured variational language for quantum many-body wave functions, with entanglement controlled by a bond dimension $D$.
Matrix product states (MPS)~\cite{fannes1992finitely,schollwock2011dmrg} are the standard one-dimensional (1D) example.
With algorithms such as the density matrix renormalization group (DMRG) \cite{white1992density,white1993density,schollwock2011dmrg}, time-evolving block decimation (TEBD) \cite{vidal2003efficient,vidal2004efficient}, and the time-dependent variational principle (TDVP) \cite{haegeman2011tdvp,haegeman2016unifying}, MPS have proved remarkably successful in describing ground states and low-energy dynamics in 1D.
In two dimensions (2D), projected entangled pair states (PEPS)~\cite{verstraete2004renormalization,verstraete2006criticality,cirac2021mpspeps} are a widely used class of TNS, but are significantly more difficult to contract and optimize than MPS.
Various algorithms have been developed to optimize a PEPS, including simple update \cite{jiang2008accurate}, full update \cite{jordan2008classical}, gradient-based optimization \cite{vanderstraeten2016gradient,liao2019differentiable}, TDVP \cite{puente2025efficient,dziarmaga2022gradient}, tensor renormalization group \cite{levin2007tensor,xie2009second}, and more recently belief propagation \cite{alkabetz2021belief,guo2023block}.
These methods have achieved considerable success, from reaching quantitative agreement with experiments \cite{corboz2014crystals,shi2022discovery,chi2022spin,sheng2025possible,hu2026dynamical,hu2026optimized} to competing with quantum simulators and computers \cite{pan2022sycamore,tindall2026dynamics,chen2026efficient}.
Despite these successes, the above methods still face challenges such as algorithmic instability, high computational complexity, and difficulties in controlling approximation errors.

Recently, variational Monte Carlo (VMC) optimization \cite{sorella1998sr,sandvik2007,schuch2008,wang2011} has emerged to confront the three mentioned algorithmic challenges for PEPS, at the price of sampling overhead and stochastic noise.
Due to a series of algorithmic developments \cite{liu2021accurate,wu2026sequential,chen2024minsr,chen2026rowupdate,wu2026pepstvmc,chen2026efficient,wu2025gauge}, many works of PEPS-VMC have reported, at the time of publication, competitive results for both ground states and real-time dynamics.
In parallel, VMC calculations based on neural quantum states (NQS)~\cite{carleo2017solving,lange2024review} have advanced the study of strongly correlated lattice models~\cite{carleo2017solving,schmitt2020quantum,gutierrez2022real,medvidovic2023variational,nys2024abinitio,chen2024minsr,gu2026solving}.
As in modern AI, fast GPU computation plays a pivotal role in the success of NQS.
In principle, GPUs should also accelerate PEPS-VMC, which consists almost entirely of batched tensor operations well suited to GPUs.
In practice, although PEPS-VMC runs significantly faster on GPUs than on CPUs, it can still be substantially slower than NQS-VMC on the same GPUs.

For example, a recent study of the Hofstadter fermion Hubbard model on an $8\times8$ lattice with open boundaries~\cite{gu2026spincharge} found that fermionic PEPS~\cite{wu2026sequential} with $D=12$ and NQS with determinant backflow~\cite{gu2026pareto} achieve the same ground-state accuracy. On eight NVIDIA A100 GPUs, the respective wall times per VMC step were $47$~s and $3.6$~s.
The PEPS code used in Ref.~\cite{gu2026spincharge} was already three times faster than the one used in an earlier Hubbard model calculation~\cite{gu2026solving}.
At fixed bond dimensions, sample size, and number of sweeps, the cost of a PEPS-VMC update scales linearly with the number of sites $N$, whereas several widely used NQS architectures exhibit superlinear scaling. Nevertheless, the large wall-time gap outweighed this advantage at the system size studied.

The poor GPU efficiency of PEPS-VMC is understandable --- modern GPUs are designed towards AI operations whose architecture NQS directly borrows while PEPS-VMC consists of many operations seldom seen in AI practices \footnote{For example, see \href{https://github.com/jax-ml/jax/issues/15803}{this JAX issue} on batched \texttt{QR} decompositions.}.
In this paper, we show how to improve GPU utilization in PEPS-VMC through GPU-tailored programming practices and a rewrite in CUDA \texttt{C++}.
For the $8\times 8$ Hofstadter fermion Hubbard model in Ref. \cite{gu2026spincharge}, our optimized CUDA implementation takes $5.3$~s per step on 8 NVIDIA A100 cards, compared with $21.0$~s for our optimized JAX implementation. The earlier calculation in Ref.~\cite{gu2026spincharge} took $47$~s per step.
For the real-time dynamics of a $12\times 12$ bosonic fractional Chern insulator in Ref. \cite{wu2026pepstvmc}, we reduce the wall time from $207$~s to $25.7$~s per RK4 update on two NVIDIA H200 cards.
For the ground state of the spin-$\frac{1}{2}$ \jj model with $J_2=0.5$ and open boundaries, one VMC step on an $8\times8$ lattice takes $0.98$~s on one NVIDIA H200 card, and the $D=8$ energy is lower than the earlier $D=8$ TNS-VMC result~\cite{liu2018gapless}.

This paper is organized as follows.
In Sec. \ref{sec:review}, we briefly review the PEPS-VMC algorithm.
In Sec. \ref{sec:python}, we develop the programming practices at the Python level for PEPS-VMC.
In Sec. \ref{sec:cuda}, we demonstrate how AI agents can be used to translate the Python code into CUDA \texttt{C++} to gain a finer control of the compiled GPU machine code.
In Sec. \ref{sec:results}, we present the results of the GPU-tailored optimizations.
In Sec. \ref{sec:conclusion}, we conclude and give an outlook.
\section{PEPS-VMC review}
\label{sec:review}
In VMC, the expectation value of the Hamiltonian $H$ is estimated as \begin{equation}
  \frac{\braket{\Psi|H|\Psi}}{\braket{\Psi|\Psi}} = \sum_{\vec s} p(\vec s) H_\loc(\vec s) \equiv [H_\text{loc}(\vec s)]
\end{equation}
via sampling configurations $\vec s$ from the probability distribution $p(\vec s) \equiv \abs{\braket{\vec s|\Psi}}^2/\braket{\Psi|\Psi}$ and averaging over the estimator $H_\loc(\vec s) \equiv \braket{\vec s|H|\Psi}/\braket{\vec s|\Psi}$.
$[\cdot]$ denotes statistical average with respect to $p(\vec s)$.
For a wave function parametrized by $N_p$ variational parameters $\vec\theta$, we obtain the update $\vec{\dot\theta}$ for a step of size $\delta t$ in both ground-state optimization and time evolution by solving the stochastic reconfiguration (SR) equation~\cite{sorella1998sr}:
\begin{equation}
    \vec S \, \vec{\dot\theta}  = -\delta t \,\vec F
    \label{eq:sr}
\end{equation}
where $\vec S$ is the quantum geometric tensor \cite{provost1980qgt} and $\vec F$ is the force vector.
They are estimated with the log-derivatives $O_{\alpha}(\vec s) = \braket{\vec s|\partial_\alpha \Psi}/\braket{\vec s|\Psi}$.
Given a batch of $N_b$ configurations $\vec s$ sampled from $p(\vec s)$,
we form the centered objects: $N_b \times N_p$ matrix $\O_{s\alpha} \equiv O_\alpha({\vec s}) - [O_\alpha(\vec s)]$ and $N_b$ vector $\H_{s} \equiv H_\text{loc}(\vec s) - [H_\text{loc}(\vec s)]$.
Then
\begin{equation}
  \vec S = \frac{1}{N_b} \O^\dag \O,
  \hspace{5mm}
  \vec F = \frac{1}{N_b} \O^\dag \H
  \label{eq:sf}
\end{equation}
When $N_p > N_b$, one can equivalently solve the SR equation in its dual space, known as minSR \cite{chen2024minsr}:
\begin{equation}
 \vec T y = -\delta t \, \H, \hspace{5mm} \vec T \equiv \O \O^\dag,
 \hspace{5mm} \vec{\dot\theta} = \O^\dag y
 \label{eq:minsr}
\end{equation}

\subsection{PEPS computations}
A PEPS is stored as a two-dimensional list of 5-leg tensors: \code{peps[x][y]} with shape \code{(d,D,D,D,D)} for local Hilbert space dimension $d$ and bond dimension $D$.
Given samples with batch size $N_b$, each PEPS tensor gets sliced by the samples on the physical leg and acquires shape \code{(Nb,D,D,D,D)}.
\begin{equation}
  \includegraphics[width=0.80\columnwidth]{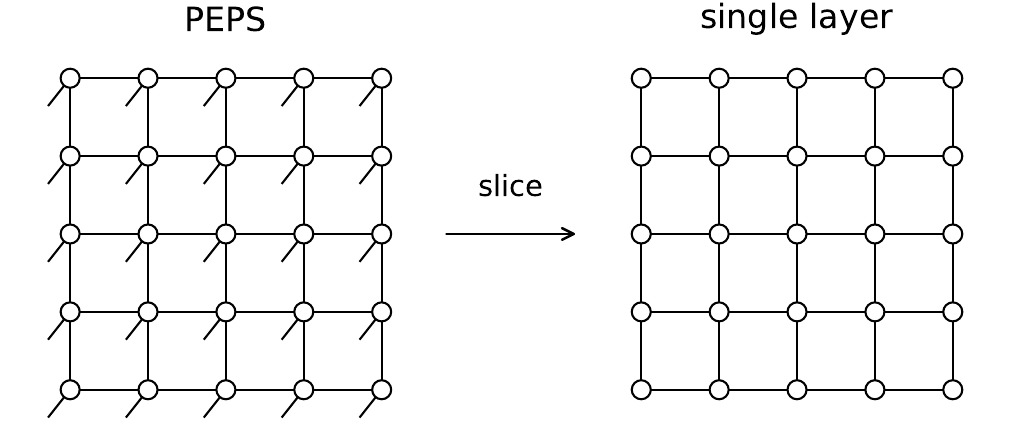}
  \label{eq:peps_slice}
\end{equation}
These batched tensors form the post-sliced single-layer PEPS network, whose approximate contraction gives the amplitude estimate $\braket{\vec s|\Psi}$.
The single-layer contraction is via an iterative computation of the boundary matrix product state (bMPS) environments, with bond dimension $D'$, from one side to another --- left and right environments (\code{LE} and \code{RE}):
\begin{equation}
  \raisebox{-0.5\height}{\includegraphics[height=11em]{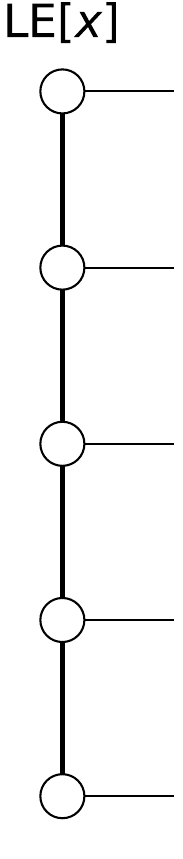}}
  \hspace{1mm}\approx\hspace{1mm}
  \raisebox{-0.5\height}{\includegraphics[height=11em]{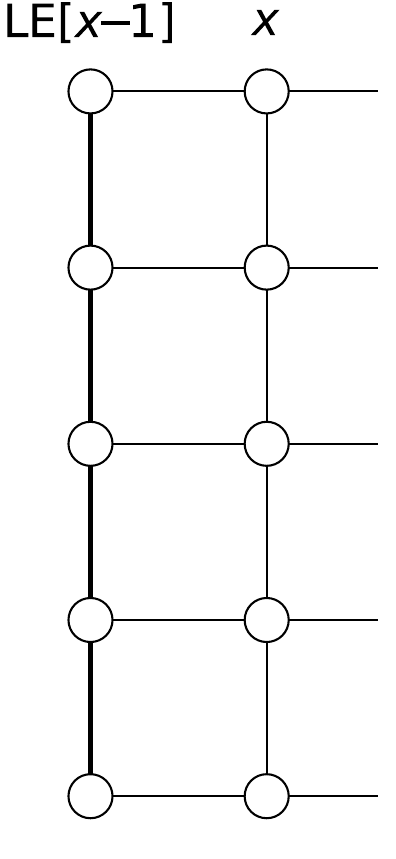}},
  \hspace{4.5mm}
  \raisebox{-0.5\height}{\includegraphics[height=11em]{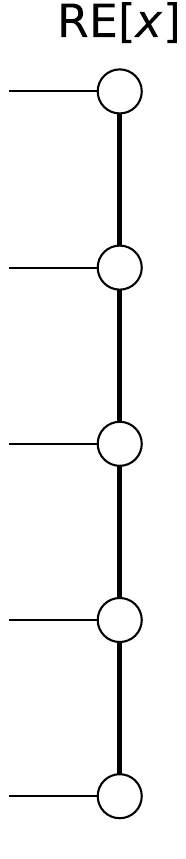}}
  \hspace{1mm}\approx\hspace{1mm}
  \raisebox{-0.5\height}{\includegraphics[height=11em]{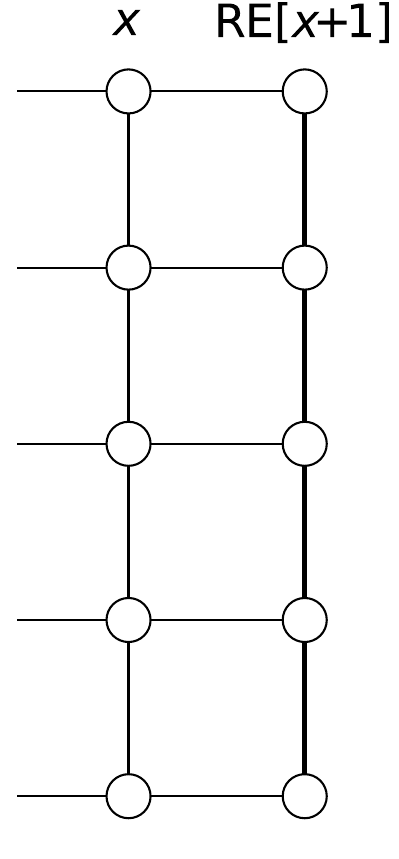}}
  \label{eq:env}
\end{equation}
Eq. \ref{eq:env} is accomplished with the standard variational MPS-MPO compression \cite{hauschild2018tenpy}, which is an iterative sweep of (i) updating the bMPS tensor with its local environment:
\begin{equation}
  \raisebox{-0.5\height}{\includegraphics[width=0.80\columnwidth]{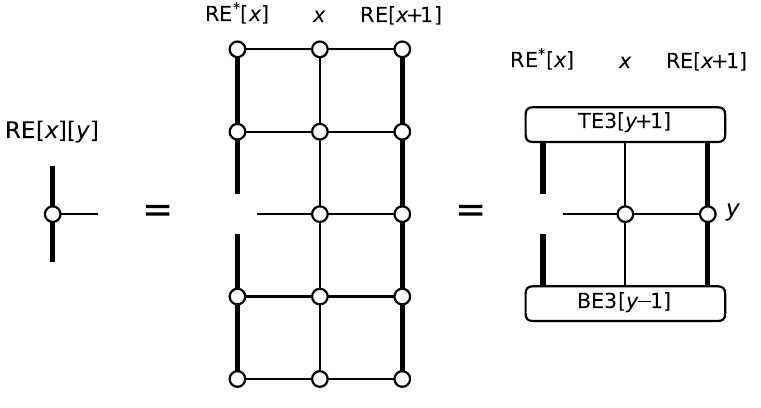}}
  \label{eq:bmps_local_env}
\end{equation}
where \code{TE3} and \code{BE3} are the top and bottom vertical environments of the three-column structure; and (ii) canonicalizing the bMPS tensor via a \code{QR} decomposition for computing the next tensor:
\begin{equation}
  \raisebox{-0.5\height}{\includegraphics[height=5em]{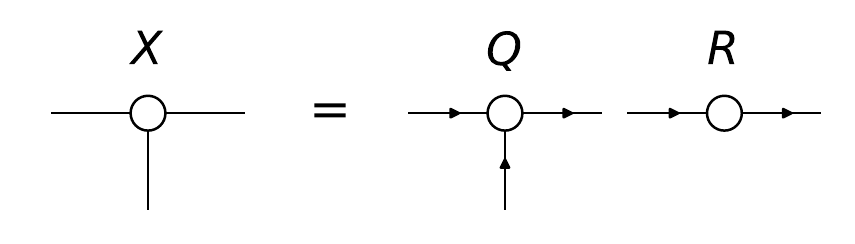}}
  \label{eq:qr}
\end{equation}
Besides bMPS variational compression, an interesting unorthodox alternative might be the newly proposed {\it matrix product belief propagation} \cite{woolls2026matrix}.

In general, for a three-column structure \code{L}, \code{W}, and \code{R}, the \code{BE3} is computed iteratively as
\begin{equation}
  \raisebox{-0.5\height}{\includegraphics[width=0.80\columnwidth]{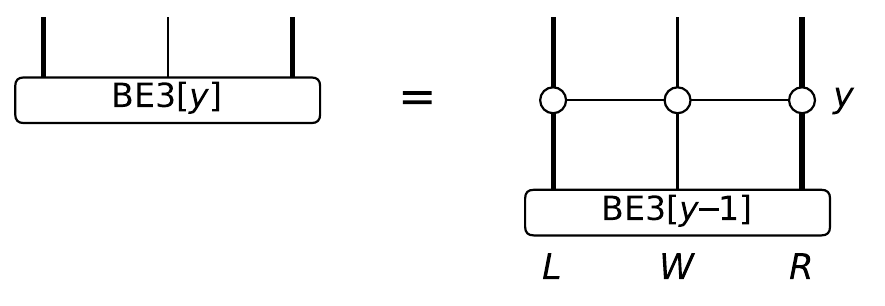}}
  \label{eq:BE}
\end{equation}
For the equivalent four-column structure \code{L}, \code{W1}, \code{W2}, and \code{R}, the \code{BE4} is computed iteratively as
\begin{equation}
  \raisebox{-0.5\height}{\includegraphics[width=0.78\columnwidth]{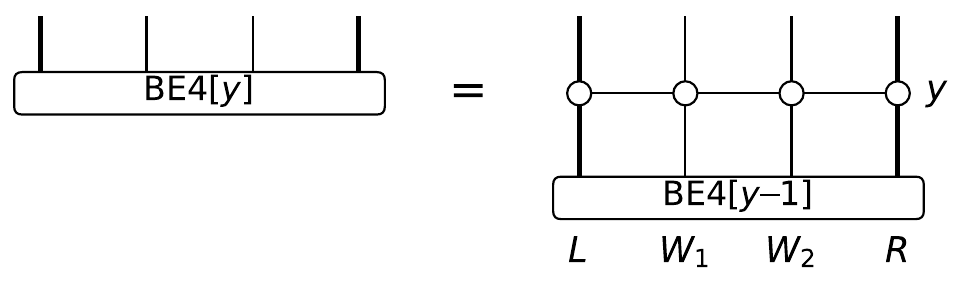}}
  \label{eq:BE4}
\end{equation}

In Markov chain Monte Carlo (MCMC) sampling, we propose nearest-neighbor hops sequentially~\cite{liu2021accurate,wu2026sequential}. The acceptance probability depends on the ratio of the proposed and current amplitudes, obtained from the following contractions for vertical hopping,
\begin{equation}
  \raisebox{-0.5\height}{\includegraphics[height=7.0em]{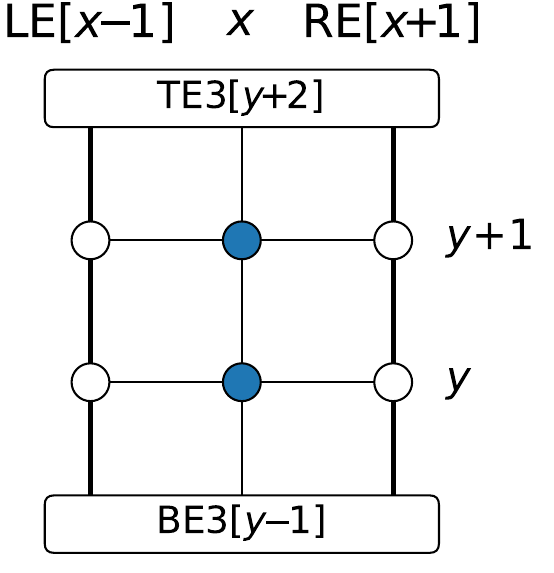}}
  \label{eq:LWR}
\end{equation}
and horizontal hopping,
\begin{equation}
  \raisebox{-0.5\height}{\includegraphics[height=7.0em]{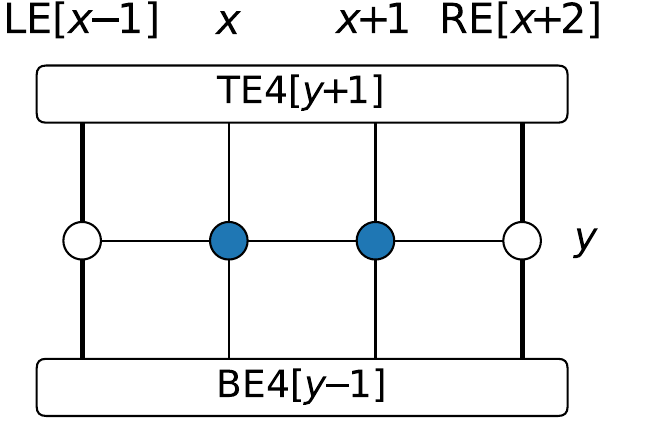}}
  \label{eq:LWR_horizontal}
\end{equation}
For each allowed hop from $\vec s$ to $\vec s'$, the contribution to the local energy is the amplitude ratio $\Psi(\vec s')/\Psi(\vec s)$ multiplied by the Hamiltonian matrix element $\braket{\vec s|H|\vec s'}$.\footnote{The cost of Eq.~\ref{eq:LWR_horizontal} scales with one more power of $D$ than that of Eq.~\ref{eq:LWR}. For large $D$, it is therefore more efficient to compute horizontal hopping by rotating the PEPS and using Eq.~\ref{eq:LWR}.}
For diagonal (next-nearest-neighbor) hopping, the corresponding contraction is
\begin{equation}
  \raisebox{-0.5\height}{\includegraphics[height=7.0em]{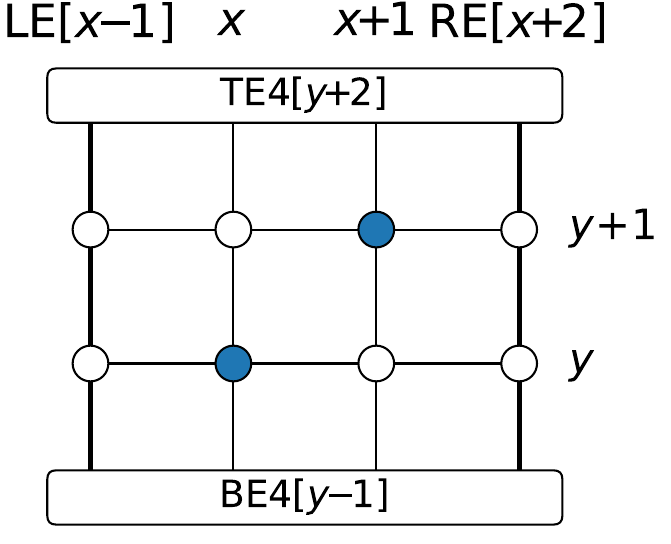}}
  \label{eq:LWWR}
\end{equation}
The derivative of $\Psi(\vec s)$ with respect to the tensor at $(x,y)$ is then computed as the contraction of the single layer network leaving a hole at site $(x,y)$:
\begin{equation}
  \frac{\partial\Psi(\vec s)}{\partial A[x,y]^{p}_{lrdu}}
  = \delta_{ {\vec s}(x,y),p} \times \code{hole}[x][y]
  \label{eq:hole}
\end{equation}
where the hole network is
\begin{equation}
  \code{hole}[x][y] =
  \raisebox{-0.45\height}{\includegraphics[height=5.5em]{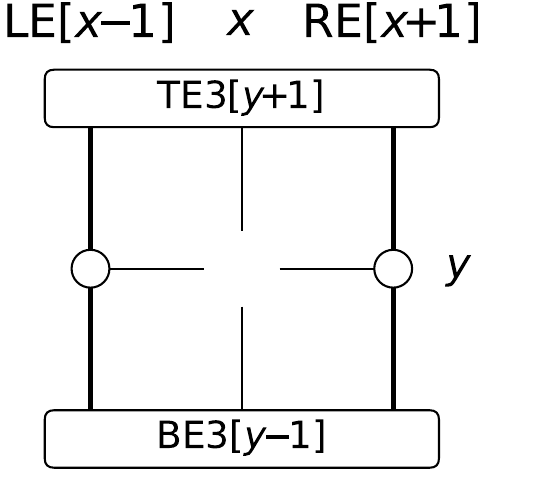}}
  \label{eq:hole_def}
\end{equation}

To summarize, PEPS-VMC is made of the following subroutines:
\begin{enumerate}
  \item \code{SL\_env}: Computing the single-layer bMPS environments \code{LE} and \code{RE}, which is composed of \code{QR} in Eq. \ref{eq:qr} and \code{local\_env} in Eq. \ref{eq:bmps_local_env}.
  \item \code{MCMC}: Monte Carlo sampling of $\vec s$ from $p(\vec s)$.
  \item \code{H\_loc}: Computing $H_\text{loc} = \braket{\vec s|H|\Psi}/\braket{\vec s|\Psi}$.
  \item \code{SL\_O}: Computing $O_\alpha(\vec s) = \braket{\vec s| \partial_\alpha \Psi}/\braket{\vec s|\Psi}$.
  \item \code{get\_S} or \code{get\_T}: Forming $\vec S$ or $\vec T$.
  \item \code{chol\_solve}: Solving the linear SR or minSR equation.
  Because $\vec S$ and $\vec T$ are positive definite, the equations can be solved via \chol decomposition of $\vec S$ or $\vec T$.
\end{enumerate}

\section{GPU optimization with Python}
\label{sec:python}
\subsection{\texttt{QR} decomposition}
Standard numerical libraries generally use Householder reflections for \code{QR} decomposition because of their numerical stability~\cite{golub2013matrix}.
Although batched Householder \code{QR} is generally less expensive than the corresponding singular value decomposition (SVD), its GPU performance on the small matrices encountered here remains unsatisfactory\footnote{At the time of writing, cuBLAS provides batched \texttt{geqrf}, which stores $Q$ implicitly as Householder reflectors, whereas cuSOLVER provides only an unbatched \texttt{orgqr} for forming $Q$. JAX therefore introduced custom batched \texttt{orgqr}/\texttt{ormqr} CUDA kernels and dispatches to them when the batch contains more than one matrix and both matrix dimensions are at most 128; otherwise, it invokes the unbatched cuSOLVER routine for each matrix. The commit notes that larger matrices would require blocked implementations based on matrix multiplication for good performance. See \href{https://github.com/jax-ml/jax/commit/753f089dad98728d6444f732323e020f109fec0d}{JAX commit 753f089}.}.
We therefore use Cholesky decomposition to implement the \code{QR} operation.
For each matrix $X\in\mathbb{C}^{m\times n}$ reshaped from a bMPS tensor, the \code{QR} decomposition $X=QR$ is realized by a \code{chol\_QR}:
\begin{align}
 R &=\operatorname{Cholesky} (X^{\dagger}X+\epsilon I) \label{eq:chol_XX}
 \\
 Q &= X R^{-1} \label{eq:tri_solve}
\end{align}
where $\epsilon \sim 10^{-12}$ is a small regulator.
The matrix inversion of $Q=XR^{-1}$ is efficient because $R$ is upper-triangular.
\chol decomposition is unstable if $X^\dag X$ is singular, which occurs if $D'$ is unnecessarily large, in which case one is advised to simply use a smaller $D'$.

Two further savings in the bMPS compression are purely algorithmic.
First, the variational compression starts from a random bMPS, which must be in canonical form but need not be the canonical form of any particular random state.
Instead of canonicalizing a random MPS by the sequential sweep of Eq.~\ref{eq:qr}, in which every \code{QR} waits for the $R$ factor of the previous site, we draw the random tensors with the bond dimensions that the sweep would produce and orthonormalize every site independently.
Second, in a two-column MCMC sweep from left to right, each measurement provides the right environments that the next sweep needs, except after the burn-in sweep, which is not measured.
Running the burn-in sweep from right to left, as an ordinary sweep on the mirrored lattice, makes the left environments it produces exactly the right environments of the first measured sweep, which saves one \code{SL\_env} per RK stage.
\subsection{Small-o log-derivative}
\label{sec:small_o}
A tensor network state can be viewed as a mixture-of-experts \cite{jacobs1991adaptive,jordan1994hierarchical,shazeer2017outrageously,fedus2022switch} generative model, where each configuration $\vec s$ only ``activates'' a subset of the total tensor elements.
This perspective has been thoroughly discussed in Ref. \cite{wu2026pepstvmc}, which we briefly review here for completeness.
The main practical benefit is a factor of $d$ reduction in the memory required to store the log derivatives during minSR.

Specifically, Eq.~\ref{eq:hole} shows that the uncentered log derivative satisfies
\begin{equation}
 O[x,y]^p_{lrdu}(\vec s)=0\quad\text{if}\quad p\ne \vec s(x,y).
\end{equation}
It is therefore sufficient to store the small-$o$ object
\begin{equation}
 o[x,y]_{lrdu}(\vec s)
 \equiv \frac{1}{\Psi(\vec s)} \frac{\partial \Psi(\vec s)}{\partial A[x,y]^{\vec s(x,y)}_{lrdu}},
\end{equation}
which retains only the physical slice selected by each sample.
The minSR matrix can be recovered without materializing the full $O$.
In practice, the sum over parameters in $\vec T=\O\O^\dagger$ is accumulated over the $d$ physical sectors as ordinary dense matrix multiplications, retaining GPU efficiency without storing the inactive tensor derivatives.

\subsection{Mixed-precision}
In VMC, for the computations in Eqs. \ref{eq:env}--\ref{eq:hole}, one does not need higher numerical precision than the statistical noise.
This gives us a lot of room in doing computation in lower precision, contrary to the double-precision standard of scientific computing.
This is in fact a key aspect of AI Infrastructure: language models, whose training is also stochastic in nature, are nowadays trained even in FP4 precision.
Consequently, modern GPUs are disproportionately faster at lower precision by design, making mixed-precision almost a necessity.

In PEPS-VMC, we retain double precision for Cholesky--QR and for forming and solving the SR or minSR system. Most tensor contractions can use lower precision.
Table~\ref{tab:precision} summarizes the arithmetic precision used in the optimized implementations; tensor storage formats may differ. The successive implementations in Sec.~\ref{sec:hubbard} introduce these choices in stages.
\begin{table}[t]
\caption{Arithmetic precision and computational complexity of the main PEPS-VMC subroutines in the optimized implementations. A dash denotes the same precision as for ground states.}
\label{tab:precision}
\centering
\small
\setlength{\tabcolsep}{4pt}
\begin{tabular}{@{}lllll@{}}
\toprule
Operation & \shortstack[l]{GS\\precision} & \shortstack[l]{Dynamics\\precision} & Complexity & Eq. \\
\midrule
\code{chol\_QR} & FP64 & -- & $D'^3D$ & \ref{eq:chol_XX}, \ref{eq:tri_solve} \\
\code{local\_env} & TF32 & -- & $D'^2D^4$ & \ref{eq:bmps_local_env} \\
\code{MCMC} & TF32 & -- & $D'^2D^4$ & \ref{eq:LWR} \\
 & & & $D'^2D^5$ & \ref{eq:LWR_horizontal} \\
\code{H\_loc} & FP16 & TF32 & $D'^2D^4$ & \ref{eq:LWR} \\
 & & & $D'^2D^5$ & \ref{eq:LWR_horizontal}, \ref{eq:LWWR} \\
\code{SL\_O} & FP16 & TF32 & $D'^2D^4$ & \ref{eq:hole} \\
\code{get\_S} & FP64 & -- & $N_p^2 N_b$ & \ref{eq:sf} \\
\code{get\_T} & FP64 & -- & $N_b^2 N_p$ & \ref{eq:minsr} \\
\code{chol\_solve} & FP64 & -- & $N_p^3$ & \ref{eq:sr} \\
 & & & $N_b^3$ & \ref{eq:minsr} \\
\bottomrule
\end{tabular}
\end{table}

\subsection{FP64 precision with INT8 arithmetic}
\label{sec:ozaki}
On GPUs such as the H800 and RTX PRO 6000, FP64 throughput is disproportionately low relative to lower-precision throughput. Forming the minSR matrix in FP64 (\code{get\_T}) can therefore be prohibitively expensive.
Remarkably, the Chinese remainder theorem (CRT)~\cite{lam2004fleeting} can be used to emulate FP64 matrix multiplication with INT8 compute, via algorithms like the Ozaki scheme~\cite{ozaki_dgemm_int,ozaki2}.
On H800 the INT8 Tensor-Core throughput is about $1900$ times the FP64 throughput, and on RTX PRO 6000 about $500$ times, compared with about $30$ on A100 and H200.

Even though $O$ comes in with low precision, the minSR matrix $\vec T=OO^\dagger$ must be accumulated in double precision, because it is often near-singular and the positivity of $\vec T$ is essential for the success of the Cholesky decomposition during the minSR solve.
In the Ozaki scheme, each row of $O$ and each column of $O^\dagger$ is first scaled by a power of two set by its largest entry, which turns its entries into integers on a common scale.
Each integer is then represented by its residues modulo a set of pairwise coprime moduli just below $256$, each residue fitting in one byte.
For every modulus, the product of the residue matrices is one INT8 matrix multiplication with INT32 accumulation, and the CRT reconstructs the integer product exactly from these residues, as long as it is smaller than the product of the moduli.
Undoing the scaling gives the FP64 result.
Integer arithmetic does not round, so every product and accumulation is exact, and the only error is the conversion of the scaled entries to integers.
More moduli represent wider integers, and hence more mantissa bits, at a proportional cost: one FP64 matrix multiplication becomes one INT8 matrix multiplication per modulus plus the reconstruction.

\begin{figure}[t]
\centering
\includegraphics[width=\columnwidth]{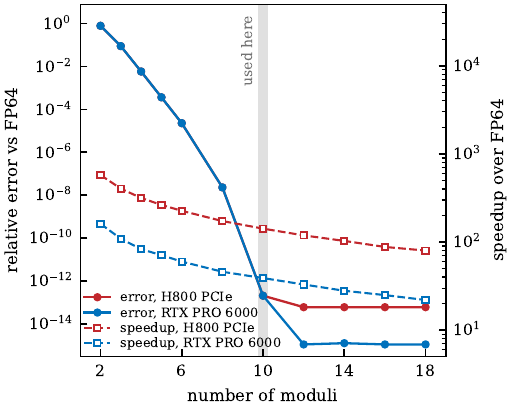}
\caption{\label{fig:moduli}%
The minSR matrix emulated with the INT8 Ozaki scheme as a function of the
number of moduli, on random single-precision data of the shape the calculation
uses ($N_b=4096$, contracted length $8\times10^{4}$), the same array on both
cards.
Left axis: relative error against the FP64 minSR matrix of the same data on the
same card.
Right axis: speedup over that same FP64 product on the same card.
}
\end{figure}

Figure~\ref{fig:moduli} shows the accuracy and the speed of the emulated minSR matrix as a function of the number of moduli, using the GEMMul8 implementation~\cite{gemmul8}.
The error falls by twelve orders of magnitude from two to ten moduli.
With the ten moduli we use, the minSR matrix agrees with the FP64 one to $2\times10^{-13}$, essentially the full double precision; beyond that, the error saturates at a card-dependent level set by the rounding of the FP64 reference itself.
At ten moduli, forming the minSR matrix is about $140$ times faster than in FP64 on H800 and $39$ times faster on RTX PRO 6000.
On A100 and H200, whose FP64 compute is not cut, we simply promote $O$ to double precision.

\subsection{Reduced hopping terms}
\label{subsec:reduced_hopping}
The Hamiltonians considered here contain hopping or spin-exchange terms such as $c_{i\sigma}^\dagger c_{j\sigma}$, $b_i^\dagger b_j$, or $S_i^+S_j^-$ acting on the two blue sites in Eqs.~\ref{eq:LWR}--\ref{eq:LWWR}.
Let $s_i$ and $s_j$ denote the binary occupations relevant to the hop. For spinful fermions, these are the occupations of the spin species $\sigma$ being moved; for spin-$\tfrac12$ exchange, they label the two spin states.
If $s_i=s_j$, the corresponding matrix element vanishes, so we need not evaluate the amplitude ratio for that term in $H_\loc$.
We therefore perform the contractions in Eqs.~\ref{eq:LWR}--\ref{eq:LWWR} only for the $N_r$ samples with $s_i\ne s_j$.
The reduced batch size $N_r$ varies from bond to bond, whereas \code{jax.jit} expects static array shapes.

To avoid triggering a new \code{jax.jit} compilation for every value of $N_r$, we bucket $N_r$ into multiples of, say, $256$ and pad the batch with inactive samples, whose contractions in Eqs. \ref{eq:LWR}--\ref{eq:LWWR} are allowed to evaluate to zero.
The re-compilation is removed in Sec.~\ref{sec:dynbatch}, once the contraction is a hand-written kernel that can be told at run time how many of the padded samples are real.

\subsection{$\Z_2$-sparse arrays}
\label{sec:z2gpu}
Tensors in fermion PEPS \cite{kraus2010fpeps,corboz2010fpeps,wu2026sequential} carry a parity structure on their legs, and have zero entries if the leg charges violate parity conservation:
\begin{equation}
P(p) + P(l) + P(r) + P(d) + P(u) \not= 0 \text{
mod } 2 .
\label{eq:parity}
\end{equation}
Here $P$ denotes the parity charge, and $p,l,r,d,u$ are the physical, left, right, down, and up PEPS tensor legs.
One needs a data structure that avoids the explicit storage and computation of these structural zeros.
On CPUs, the sparse operations are easily realized by looping over the allowed data blocks, as done in standard TNS packages \cite{hauschild2018tenpy,hauschild2024tenpy,fishman2022itensor}.
On GPUs, explicit loops over many small blocks are inefficient. A further complication is that slicing the tensors by sampled configurations gives each tensor a sample-dependent charge:
\begin{equation}
P(l) + P(r) + P(d) + P(u) = s_i \text{
mod } 2
\label{eq:parity_2}
\end{equation}
where $s_i$ is the parity of the sampled configuration at site $i$.

To keep the storage and computation as dense and uniform as possible, we store a batched $\Z_2$ array $\W$ as a tuple $(q, W)$, where $q$ is the batched charge and $W$ is the batched data tensor containing only parity-allowed entries.
The shape of $W$ is the same as that of $\W$, except on a chosen leg $z$ where the parity degree of freedom is suppressed.
The missing parity on this leg can be recovered by $q$ and the parities of the other legs.
Then all samples share the same array shape, but the parity sector represented by each sample can still vary through its charge label.

As an illustration, consider a \code{tensordot} contraction between two such arrays $(q_A,A)$ and $(q_B,B)$ over a set of paired legs.
Let $o_A$, $o_B$, and $c$ be the summed parities of the open legs of $A$, the open legs of $B$, and the common contracted legs.
Parity conservation  requires the output charge to be
\begin{equation}
  q_{AB}=(q_A+q_B)\bmod 2 .
\end{equation}
The contraction is carried out by first deciding which side of the output keeps the implicit parity leg.
If it is put on the $A$ side, the explicit open legs on the $B$ side are split into the two sectors $\beta=o_B=0,1$.
For a fixed $\beta$, the parity on the contracted multi-index is fixed to $c\equiv q_B+\beta$, and the compatible parity of the open $A$ legs is $o_A\equiv q_{AB}+\beta$.
Writing $\alpha$, $\gamma$, and $\kappa$ for the open-$A$, open-$B$, and contracted multi-indices, and $\mathcal K_c$ for contracted multi-indices of total parity $c$, the two dense contractions are therefore
\begin{equation}
  \begin{aligned}
  (C_\beta)_{\alpha\gamma}
  &=
  \sum_{\kappa\in\mathcal K_{q_B+\beta}}
  A_{\alpha\kappa}B_{\kappa\gamma},\\
  P(\alpha)&=q_{AB}+\beta,\quad
  P(\gamma)=\beta .
  \end{aligned}
\end{equation}
Here each $C_\beta$ is an ordinary dense tensor contraction after grouping the compatible indices into dense blocks.
The final output is assembled by placing $C_0$ into entries whose open-$B$ parity is even and $C_1$ into entries whose open-$B$ parity is odd; the missing parity on the implicit output leg is then determined by $q_{AB}$ and the other output parities.
In this way, the \code{tensordot} is reduced to two dense batched contractions plus a parity-sector assembly, so the computation remains compatible with static-shape GPU kernels while the forbidden entries are never materialized.

\subsection{Lattice symmetry}
In conventional PEPS calculations, lattice symmetries can be encoded at the tensor level by, for example, requiring each tensor be rotationally-invariant for rotational symmetry.
Such sparse representations, however, introduce irregular memory access and many small operations, and therefore do not make efficient use of GPUs.
We instead keep every PEPS tensor dense and impose the lattice symmetry by identifying tensors at distant sites related by a symmetry operation.
All tensors in one orbit share the same variational tensor parameters.
Sharing parameters across distant sites makes local tensor updates less straightforward in conventional PEPS calculations, but is well suited to sampling.

For example, for square lattices, we can impose the $C_4$ rotational symmetry by identifying tensors at sites related by the $C_4$ symmetry operation, with the virtual legs permuted consistently.
This parameter sharing guarantees
\begin{equation}
  \Psi(R\vec s)=\Psi(\vec s),\qquad R\in C_4,
\end{equation}
while all amplitude, local-energy, and log-derivative evaluations remain ordinary dense tensor contractions.
It also reduces the number of independent variational parameters and hence the memory and computational costs of SR.

Imposing a lattice symmetry can restrict the states a PEPS can represent, so the symmetry should be chosen to match the target state.
For a symmetry group $G$, each sample contributes to the derivative of a shared parameter through up to $|G|$ symmetry-related sites. These contributions are correlated, so the gain in effective sample size need not equal $|G|$.
We employ this strategy in the \jj example in Sec.~\ref{sec:j1j2}.

\section{GPU optimization with CUDA}
\label{sec:cuda}
JAX is a powerful just-in-time compiled array programming framework.
Its high-level array expressions are traced and lowered to the Accelerated Linear Algebra (XLA) compiler, which optimizes the resulting computation and generates code specialized to the target GPU.
In this process, XLA assigns layouts and buffers for intermediate tensors, fuses compatible operations to reduce memory traffic, and selects suitable GPU implementations for matrix multiplication.
However, because globally optimal compilation is NP-hard \cite{castaneda2019survey}, XLA deliberately searches a restricted transformation space, leaving many optimizations unexplored.

Writing a specialized kernel by hand is therefore a practical approach.
This strategy has already delivered substantial performance gains in other computational communities, including machine learning and lattice gauge theory.
In machine learning, FlashAttention \cite{dao2022flashattention} fuses and tiles the attention computation to avoid materializing the quadratic-size attention matrix and reduce repeated reads and writes to GPU high-bandwidth memory (HBM). FlashFormer \cite{nrusimha2025flashformer} fuses the forward pass of a language model to reduce the overhead of launching many separate kernels.
In lattice gauge theory, QUDA \cite{clark2010quda} deliberately performs additional arithmetic to reduce memory traffic, illustrating that a higher arithmetic cost can improve GPU performance when memory bandwidth is the bottleneck.
These examples illustrate how kernel-level control can expose optimizations that are difficult for an array-level compiler to discover.
However, developing a high-performance kernel requires a design tailored to the problem, its runtime parameters, and the target hardware---an investment of expert time that is often impractical for small research groups.

\subsection{AI-assisted optimization workflow}
\label{sec:aiagent}

Recent advances in AI have changed the landscape. An AI agent can now run a long-running, largely autonomous optimization loop---profiling a program, locating performance hotspots, generating CUDA kernels, compiling and testing them, and refining them from measured performance---turning high-performance CUDA development from a specialist's long-term undertaking into a practical workflow for research codes.
The loop identifies many bottlenecks in TNS-VMC and suggests corresponding optimization opportunities.
The following subsections discuss the optimizations possible with the help of AI agents.

\subsection{Kernel fusion}
\label{sec:fusion}
Tensor contractions dominate the PEPS-VMC subroutines of Sec.~\ref{sec:review}.
At the Python level, a contraction network such as Eqs.~\ref{eq:BE}--\ref{eq:LWWR} is written as one \code{jnp.einsum}, for which \code{opt\_einsum} selects the sequence of pairwise contractions with the lowest arithmetic cost.
XLA fuses elementwise operations into neighboring kernels, but each pairwise contraction is lowered to a separate matrix-multiplication call, and its output is written to HBM before the next one reads it.
The cost model of \code{opt\_einsum} ignores this traffic, although most PEPS-VMC contractions are memory-bound.

We take the four-column bottom-environment recurrence of Eq.~\ref{eq:BE4} as an example, which \code{MCMC} and \code{H\_loc} need for the horizontal and diagonal hoppings of Eqs.~\ref{eq:LWR_horizontal} and \ref{eq:LWWR}:
\begin{equation}
  \raisebox{-0.5\height}{\includegraphics[width=0.78\columnwidth]{diagram/BE4/figure.pdf}}
  \label{eq:btd_network}
\end{equation}
where the thick and thin legs are bMPS bonds of dimension $D'$ and PEPS bonds of dimension $D$, respectively.
As for every contraction in Sec.~\ref{sec:review}, all tensors carry the sample index of Eq.~\ref{eq:peps_slice}, which is never contracted and is suppressed in the diagrams.

The optimal contraction path absorbs $L$, $W_1$, $W_2$, and $R$ one at a time, producing the intermediates $I_1$, $I_2$, and $I_3$:
\begin{equation}
  \raisebox{-0.5\height}{\includegraphics[width=0.78\columnwidth]{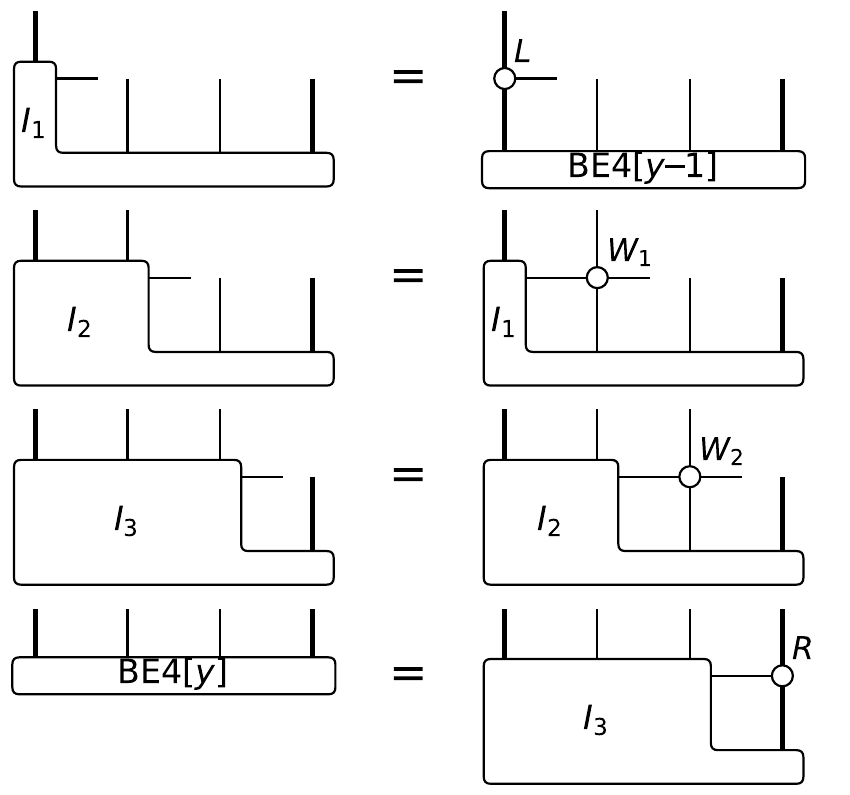}}
  \label{eq:btd_order}
\end{equation}
The four steps cost $D'^3D^3$, $D'^2D^5$, $D'^2D^5$, and $D'^3D^3$ per sample, respectively.
In JAX, Eq.~\ref{eq:btd_order} is executed as four separate batched matrix multiplications.
Each intermediate has two open bMPS legs and three open PEPS legs, i.e., $D'^2D^3$ entries per sample, a factor of $D$ more than \code{BE4[y-1]}, and is written to HBM by one multiplication and read back by the next.
For $D=8$, $D'=24$, and $N_b=4096$ in single precision, each intermediate occupies $4.8$~GB, and the contraction moves about $30$~GB through HBM, whereas the operands and the result amount to only $1.5$~GB.
The arithmetic intensity is then about $14$ flops per byte, well below the ratio of Tensor-Core throughput to HBM bandwidth, which is of order $10^2$ flops per byte on current data-center GPUs.

For these dimensions, the input tensors occupy about $0.2$~MB per sample in single precision, just within the shared-memory limit of one thread block on an H200 ($227$~KB). Each intermediate, however, occupies about $1.2$~MB per sample and cannot be stored there in full.
In the ideal limit in which a fused kernel reads each input once, produces and consumes intermediate tiles entirely on chip, and writes only \code{BE4[y]} back to HBM, the traffic would fall to about $1.5$~GB. At unchanged arithmetic cost, this would increase the arithmetic intensity by a factor of twenty.
Reaching this bound requires a tiling strategy that fits the input and intermediate data needed at each step into shared memory and registers without reloading inputs or recomputing intermediates.
Assigning one block per sample provides $N_b$ independent thread blocks for the GPU to schedule.
Similar opportunities for fusion arise in the three-column recurrence of Eq.~\ref{eq:BE}, the hopping contractions of Eqs.~\ref{eq:LWR}--\ref{eq:LWWR}, the local-environment update of Eq.~\ref{eq:bmps_local_env}, and the successive stages of \code{chol\_QR} in Eqs.~\ref{eq:chol_XX} and \ref{eq:tri_solve}.
Whether a fused kernel outperforms a sequence of library calls depends on the shapes, since the library calls run large batched matrix multiplications on Tensor Cores; the point is that fusion, and the choice of which part of a chain to fuse, is available only at the kernel level.

\subsection{Memory layout}
\label{sec:layout}
A pairwise contraction is executed as a matrix multiplication only after the contracted legs of each operand are made contiguous.
XLA assigns the memory layouts of all intermediate tensors and inserts the tensor transpositions required between successive contractions.
These layouts are not under the control of the Python code: rewriting an \code{einsum} in a different order or as explicit \code{dot\_general} calls compiles to the same program.
In our JAX implementation of the boundary-MPS compression at $D=10$, stand-alone transpositions take about $40\%$ of the GPU time.

At the kernel level, the layout becomes part of the design.
We take as an example the absorption of the $R$ factor of Eq.~\ref{eq:qr} into the next bMPS tensor $X$, which occurs at every site of every sweep of the compression in Eq.~\ref{eq:env}:
\begin{equation}
  \raisebox{-0.5\height}{\includegraphics[height=5em]{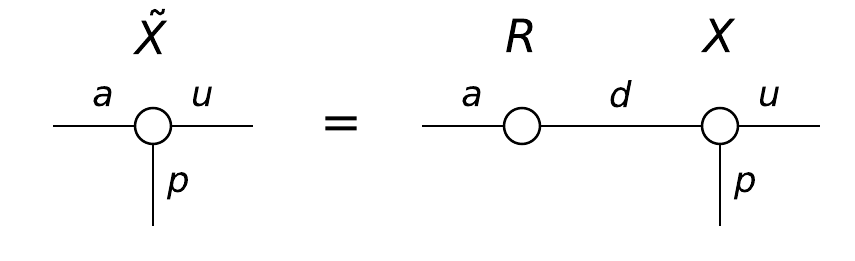}}
  \label{eq:absorb_R}
\end{equation}
Here $d$ and $u$ are the bMPS bonds of dimension $D'$ to the lower and upper neighbors, $p$ is the leg of dimension $D$ attached to the PEPS column, and $\tilde X_{pau}=\sum_d R_{ad}X_{pdu}$.
The bMPS tensors are stored with their legs in the order $p,d,u$, so the contracted leg $d$ lies between the two open legs of $X$.
A matrix multiplication requires the contracted leg at one end of each operand: at the array level, $X$ is first transposed to the order $d,p,u$, and the product, which comes out in the order $a,p,u$, is transposed back to $p,a,u$.
Both transpositions read and write a whole bMPS tensor.
In a kernel, the contraction is instead organized around the storage order.
For each value of $p$, the block of $X$ with legs $d,u$ is a contiguous $D'\times D'$ matrix, and Eq.~\ref{eq:absorb_R} reduces to independent matrix products,
\begin{equation}
  \raisebox{-0.5\height}{\includegraphics[height=5em]{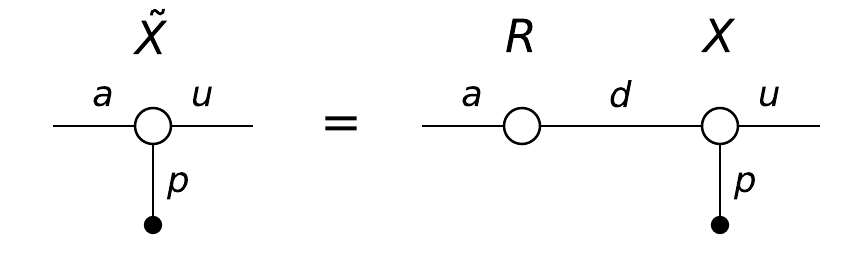}}
  \label{eq:absorb_R_slice}
\end{equation}
where the black dot fixes the value of $p$.
These $N_bD$ products, one for each sample and each value of $p$, are evaluated as a batched matrix multiplication over both, with $R$ shared by all values of $p$ of a sample, e.g., as $D$ strided-batched calls over the samples, one for each value of $p$.
Every call reads $X$ in place and writes $\tilde X$ directly in its storage order.
For $D=8$, $D'=24$, and $N_b=4096$ in single precision, $X$ occupies $75$~MB; the batched product moves about $160$~MB through HBM, whereas the two transpositions raise this to about $460$~MB.

The same freedom applies throughout.
A matrix-multiplication library can read an operand as transposed or conjugated in place, so no copy is needed whenever the contracted legs are already contiguous on either side.
The output order of each contraction can be chosen such that the next contraction consumes it directly, and legs of dimension one can be dropped by a free reshape.
Bookkeeping operations, such as reversing the site order of a boundary MPS or swapping its two bond legs between sweeps, need not move any data, since a kernel can read the original tensor with modified strides.
When a permutation is unavoidable, it can be folded into the loads or stores of the neighboring kernel, or performed with vectorized loads and shared-memory tiles such that both reading and writing are coalesced.

\subsection{Data movement within a kernel}
\label{sec:traffic}
\begin{figure}[t]
\centering
\includegraphics[width=\columnwidth]{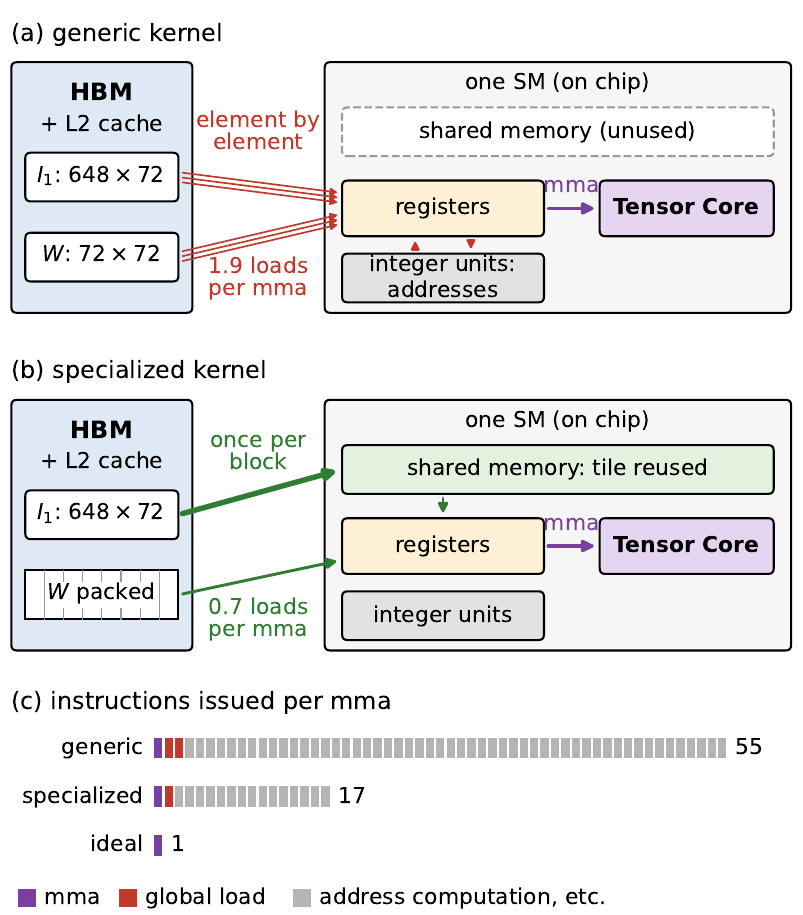}
\caption{Data flow through the GPU memory hierarchy for the contraction of Eq.~\ref{eq:bt3_step} in the Hubbard calculation of Sec.~\ref{sec:hubbard}, for one parity sector of one sample.
(a) The generic kernel loads every element of both operands from global memory, i.e., the HBM and its caches, into registers, computing its address on the integer units, and leaves the shared memory unused.
(b) The specialized kernel loads a tile of $I_1$ once per thread block into shared memory, where it is reused by all warps of the block, and reads $W$, repacked in fragment order, with loads from consecutive addresses.
(c) Instructions issued per Tensor-Core instruction (\code{mma}, $2048$ multiply-additions), measured with Nsight Compute on an A100 GPU for the generic and the specialized kernel, of which $1.9$ and $0.7$ are global loads, compared with the ideal of one.}
\label{fig:gpu_memory}
\end{figure}

Kernel fusion (Sec.~\ref{sec:fusion}) can eliminate HBM traffic for intermediate tensors, leaving only the compulsory reads of the operands and writes of the results in the ideal case.
Within a kernel, the operands must still be brought from the HBM, through the caches, to shared memory and registers, where the compute units take them, and this data movement, together with the instructions that issue the loads, rather than the arithmetic itself, often limits the speed.
Fig.~\ref{fig:gpu_memory} sketches the GPU memory hierarchy involved.
The tensors reside in the HBM, which is large but far from the compute units.
Loads from it, called global loads, pass through an L2 cache shared by all SMs and an L1 cache in each SM, and take from tens of clock cycles, when served by the L1 cache, to several hundred, when they reach the HBM.
Each streaming multiprocessor (SM) has on the order of $100$~KB of on-chip shared memory, which threads in a block can use to exchange data. The SM's register file is shared across resident threads, but each thread has its own private set of registers.
The Tensor-Core instructions used here read their operands from registers.
One such instruction, \code{mma} (matrix multiply-accumulate), is issued jointly by a warp of $32$ threads and multiplies two small matrix tiles, whose shapes depend on the precision; for the FP16 operands of the example below, it multiplies a $16\times16$ by a $16\times8$ tile, i.e., performs $2048$ multiply-additions.
For this, every thread must hold specific elements of the two tiles, called fragments, in its registers.
Ideally, a kernel issues little besides these \code{mma} instructions: each operand tile is loaded once into shared memory and reused from there by many \code{mma} instructions, so that well below one global load is needed per \code{mma}.

How closely a kernel approaches this ideal depends on how the operands are cut into tiles, how the tiles are distributed among the threads, and in which order the operands are stored, and the best choices depend on the shapes of the tensors.
Since the lattice size, bond dimensions, and batch size are fixed during a calculation, a hand-written kernel lets the tiling, the register use, and the assignment of work to threads be designed for each shape configuration.

We take the Hubbard calculation of Sec.~\ref{sec:hubbard} as an example, in which the three-column recurrence of Eq.~\ref{eq:BE} is evaluated in FP16 for the vertical hopping in \code{H\_loc}.
Analogously to Eq.~\ref{eq:btd_order}, the recurrence is carried out as three pairwise contractions, the second of which absorbs $W$ into the product $I_1$ of \code{BE3[y-1]} and $L$:
\begin{equation}
  \raisebox{-0.5\height}{\includegraphics[height=5.5em]{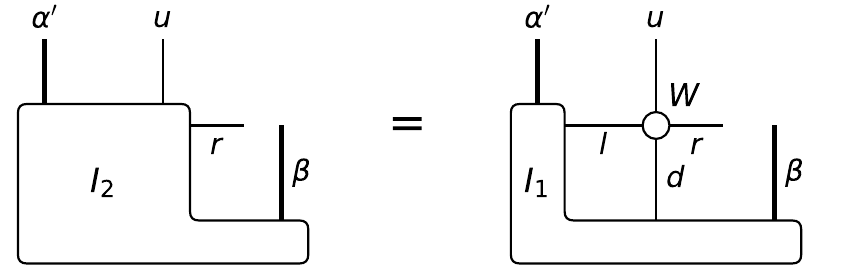}}
  \label{eq:bt3_step}
\end{equation}
With the legs $\alpha',\beta$ of $I_1$ as rows and $l,d$ as columns, $I_1$ is a $D'^2\times D^2$ matrix, and $W$, with rows $l,d$ and columns $r,u$, is a $D^2\times D^2$ matrix.
For $D=12$ and $D'=36$, the $\Z_2$ structure of Sec.~\ref{sec:z2gpu} splits both matrices into two parity sectors, so that Eq.~\ref{eq:bt3_step} consists, for every sample, of two products of a $648\times72$ block of $I_1$ and a $72\times72$ block of $W$.
A generic kernel for this step, Fig.~\ref{fig:gpu_memory}(a), computes the address of every fragment element from its tensor indices and loads the elements from global memory one by one, without using the shared memory.
For every \code{mma}, it issues $54$ further instructions, mostly integer arithmetic for the addresses and conversions to FP16, among them $1.9$ global loads [Fig.~\ref{fig:gpu_memory}(c) and Table~\ref{tab:k72}], and the Tensor Cores are busy only $7\%$ of the time.
The HBM bandwidth is not the bottleneck: each operand is read from the HBM essentially once, and the repeated loads are served by the caches.
The time is lost instead to issuing the helper instructions and to waiting for the cached data.
The specialized kernel, Fig.~\ref{fig:gpu_memory}(b), stages a tile of the $648\times72$ block of $I_1$ once per thread block in shared memory, where all warps of the block reuse it, and repacks $W$ in HBM into the order in which its fragments are consumed, so that the threads of a warp load their fragments from consecutive addresses without computing any element addresses.
As Table~\ref{tab:k72} shows, this reduces the instructions per \code{mma} from $55$ to $17$ and the global loads from $1.9$ to $0.7$, doubles the fraction of time in which the Tensor Cores are busy, and nearly halves the time of this step, at the same HBM traffic and with bitwise identical results.

\begin{table}[t]
\caption{Performance of the contraction of Eq.~\ref{eq:bt3_step} on one A100 GPU for the $512$ samples per GPU of the production run, with complex64 operands, for the two kernels of Fig.~\ref{fig:gpu_memory}.
Times are means of $200$ repetitions; the time of the specialized kernel includes $0.05$~ms for repacking $W$.
The counts per \code{mma}, the Tensor-Core activity, and the data read from HBM are measured with Nsight Compute.}
\label{tab:k72}
\centering
\small
\begin{tabular}{@{}lrr@{}}
\toprule
 & Generic & Specialized \\
\midrule
Time & $1.6$~ms & $0.88$~ms \\
Instructions per \code{mma} & $55$ & $17$ \\
Global loads per \code{mma} & $1.9$ & $0.7$ \\
Tensor Cores busy & $6.8\%$ & $13.4\%$ \\
Data read from HBM & $425$~MB & $406$~MB \\
\bottomrule
\end{tabular}
\end{table}

The specialized kernel is written for exactly these dimensions: the size of the shared-memory tile, the number of warps per thread block, and the fragment order of $W$ are all fixed by the $648\times72$ and $72\times72$ shapes, and a different shape configuration requires its own version.

\subsection{Fine-grained precision}
\label{sec:precision_cuda}
At the Python level, the precision belongs to the array: the data type of a tensor determines how it is stored and, together with a matrix-multiplication precision set for a scope or for the whole program, how it is multiplied.
Changing the precision of an operand therefore requires a cast, which converts every element and writes the converted copy to HBM, from where the next operation reads it again.
A compiler can fuse the cast into a kernel that it generates itself, but not into the input of a library matrix multiplication.

In a hand-written kernel, the storage format and the arithmetic precision are chosen separately.
The kernel loads the operands in their storage format and converts them in registers: each FP32 number is rounded to one FP16 number, and two such numbers are packed into one $32$-bit register, the form in which the FP16 \code{mma} instructions of Sec.~\ref{sec:traffic} take their inputs.
Since Tensor Cores have no complex arithmetic, the real and imaginary parts of complex operands are packed into separate registers, and every complex tile product is carried out as four real \code{mma}.
The \code{mma} multiplies in FP16 and accumulates in FP32, and the results are rounded to the output format only when they are stored.
For a complex64 operand, this reads $8$ bytes per element, whereas the cast followed by the multiplication reads $8$, writes $4$, and reads another $4$ bytes; the number of conversions is the same in both cases.

Each element should nevertheless be converted only once.
Data reused within a thread block are converted while being staged into shared memory, as the block of $I_1$ in the example of Sec.~\ref{sec:traffic}.
Data read by many thread blocks are better converted once into a copy, which can at the same time be rearranged into the order in which the kernel consumes it: the block of $W$ in the same example is read by all $41$ thread blocks of its sample and parity sector, and repacking it takes only $0.05$~ms.
Only at the kernel level can this choice be made separately for each operand.
Storing a tensor in FP16 in the first place halves the bytes read once more: with packed FP16 input and output, the specialized kernel of Table~\ref{tab:k72} takes $0.69$~ms instead of $0.88$~ms.
Whether this pays off in a complete calculation depends on the operations that produce and consume the tensor, which must then read and write FP16 as well.

The precision can also vary within a kernel.
Norms and scale factors can be accumulated in FP32 or FP64 while the contractions run in FP16, and a single numerically sensitive product, such as the Gram matrix $X^\dagger X$ of Eq.~\ref{eq:chol_XX}, can be formed on FP64 Tensor Cores from single-precision input while the surrounding operations stay in single precision.
This granularity realizes the assignments of Table~\ref{tab:precision} without conversions between kernels.
Finally, the kernel design depends on the precision: the \code{mma} instructions for FP64, TF32, and FP16 multiply tiles of $8\times4$ by $4\times8$, $16\times8$ by $8\times8$, and $16\times16$ by $16\times8$ elements, respectively, so the division of work among threads must be retuned when the precision of a kernel changes.

\subsection{Dynamic shapes and control flow}
\label{sec:dynbatch}
JAX compiles static programs: the shape of every array is part of the signature of a compiled function, and the control flow cannot depend on the values of the data.
As discussed in Sec.~\ref{subsec:reduced_hopping}, the dynamical reduced batch size $N_r$ must therefore be bucketed and padded, and every new bucket triggers a recompilation.
Compacting the active samples additionally requires a gather that writes a copy of the selected rows, whose cost can be comparable to the work it saves.
Similarly, a branch that depends on the sample, when vectorized over the batch, evaluates both sides for every sample.

A kernel, in contrast, handles both dynamically, and the amount of work is an ordinary run-time argument.
The buffers keep a static size, the number of active samples is passed to the kernel, and the thread blocks beyond it exit immediately, so that no recompilation occurs.
The kernels can read the operands of the active samples through an index list instead of a gathered copy.
Because each sample is handled by its own thread block, a decision taken at run time for one sample saves work only for that sample: a hopping proposal between two equally occupied sites exits early, and an iterative algorithm, such as a repeated orthogonalization in \code{chol\_QR}, can test its convergence and stop separately for each sample.

\subsection{Execution control on the host}
\label{sec:host}
A JAX program is driven by Python, which dispatches compiled XLA executables and leaves the scheduling of the GPU work to the XLA runtime.
Between executables, the GPU waits for the Python-level work of the driver.

A native driver compiles the whole VMC update, including the loops over sweeps and RK stages, so that no Python code runs between kernels.
Independent operations, such as the horizontal and diagonal hopping contractions, or the communication between GPUs and the next sampling sweep, can be placed on separate CUDA streams to execute concurrently.
The static sequence of kernels of an update can further be captured as a CUDA graph, which removes the launch overhead of its many small kernels.
In turn, a native driver must manage the device memory itself: since allocating and releasing buffers on the device synchronizes the GPU with the host, temporary buffers are taken from a persistent pool, as the XLA runtime already does.

\section{Results}
\label{sec:results}
We apply the practices of Secs.~\ref{sec:python} and \ref{sec:cuda} to three calculations: the ground-state optimization of a fermionic Hofstadter Hubbard model on eight A100 GPUs (Sec.~\ref{sec:hubbard}), the real-time dynamics of a bosonic fractional Chern insulator on two H200 GPUs (Sec.~\ref{sec:qhe_dynamics}), and the ground state of the \jj Heisenberg model (Sec.~\ref{sec:j1j2}).
We start from JAX implementations and optimize them in successive milestones, each retaining the changes of the previous one, and check the resulting physical curves against the reference calculations.
In all cases, the wall time is broken down into the subroutines listed at the end of Sec.~\ref{sec:review}, attributing each GPU kernel to the operation that launched it.

\subsection{Ground state of the Hofstadter Hubbard model}
\label{sec:hubbard}

The fermionic benchmark is the half-filled triangular-lattice Hofstadter Hubbard model of Ref.~\cite{gu2026spincharge},
\begin{equation}
H=-\sum_{\langle ij\rangle,\sigma}t_{ij}c^\dagger_{i\sigma}c_{j\sigma}+\mathrm{h.c.}
+U\sum_i\bar n_{i\uparrow}\bar n_{i\downarrow},
\label{eq:trihubbard_hamiltonian}
\end{equation}
where $\langle ij\rangle$ denotes nearest-neighbor bonds of the triangular lattice, $\bar n_{i\sigma}=n_{i\sigma}-\tfrac12$, and the hopping amplitudes $t_{ij}$ have unit magnitude and Peierls phases that give a flux $\pi/2$ through each elementary triangle. We use an $8\times8$ lattice with open boundaries, $U=13$, and $N_\uparrow=N_\downarrow=32$. Energies are total energies for the particle-hole-centered interaction above.
The variational ansatz is a fermionic PEPS with bond dimension $D=12$ and
boundary dimension $D'=36$, optimized using $4096$ walkers distributed
over 8 NVIDIA A100 GPUs.
Each optimization step performs two Metropolis sweeps, in the original and a rotated frame, evaluates the local energy and log-derivatives for all $3.15\times10^6$ variational parameters, and updates the parameters through a complex minSR solve distributed across the eight devices.
In Ref.~\cite{gu2026spincharge}, this calculation, implemented in pure JAX, took $47$~s per VMC step.

With the practices of Sec.~\ref{sec:python}, the JAX implementation (M1) takes $21.00$~s per update.
M2 is a literal rewrite of M1 in CUDA \code{C++}. XLA already fuses operations and plans memory, whereas the literal rewrite allocates temporary buffers for individual contractions. M2 takes $1771.23$~s per update, although its GPU operations total only $116.52$~s. The trace shows that the preparation threads spend nearly all their time inside device-memory allocation and deallocation calls, including the waits within those calls, which synchronize the GPU with the host (Sec.~\ref{sec:host}).

We then optimize the CUDA implementation in stages, each retaining the changes of the previous one and each drawing on the techniques of Sec.~\ref{sec:cuda}. Table~\ref{tab:hubbard_opt} summarizes the sequence and includes the published JAX result (M0) for reference. AI-assisted development facilitates the repeated implementation and profiling needed for these changes.

\begin{table}[t]
\caption{Successive optimization stages for one complete VMC update of the $8\times8$, $D=12$ Hofstadter Hubbard model on eight A100 GPUs. For M1--M6, wall times are measured without profiling: one warm-up update is followed by ten timed updates, of which the last nine are averaged. M0 is the published reference.}
\label{tab:hubbard_opt}
\centering
\small
\setlength{\tabcolsep}{4pt}
\begin{tabular}{@{}lc@{}}
\toprule
Optimization stage & Time/update \\
\midrule
M0: Published JAX reference & $47.06$~s \\
\midrule
M1: Optimized JAX & $21.00$~s \\
M2: Literal CUDA rewrite & $1771.23$~s \\
M3: Layout and memory reuse & $43.16$~s \\
M4: Fusion and FP16 Tensor Cores & $8.25$~s \\
M5: Active work and minSR & $5.69$~s \\
M6: Specialized/adaptive QR & $5.33$~s \\
\bottomrule
\end{tabular}
\end{table}

M1 already uses mixed precision: sampling, environment construction, and local-energy evaluation use complex single-precision tensors with a TF32 matrix-multiplication policy. The master PEPS parameters, QR arithmetic, and SR calculation remain in complex double precision. Environments are shared between hopping and logarithmic-derivative evaluation. M2 preserves these choices, expressing the contractions and solves through GPU libraries.

M3 reduces data movement and memory-management overhead. Fixed tensor layouts allow simpler address calculations (Sec.~\ref{sec:layout}), while a retained memory pool replaces repeated synchronous allocation and release of temporary buffers (Sec.~\ref{sec:host}). Library handles and workspaces are also reused. The update time falls to $43.16$~s.

M4 fuses successive contractions (Sec.~\ref{sec:fusion}) and reuses operands within Tensor Core kernels (Sec.~\ref{sec:traffic}). Local-energy and shared logarithmic-derivative contractions use FP16 operands with FP32 accumulation and compact intermediate storage (Sec.~\ref{sec:precision_cuda}). The master parameters, QR arithmetic, and SR solve retain complex double precision. Horizontal and diagonal hopping contractions run concurrently on separate CUDA streams. Together, these changes reduce the update time to $8.25$~s.

M5 skips unnecessary work. Hopping contractions process only walkers whose occupations permit the hop (Secs.~\ref{subsec:reduced_hopping} and \ref{sec:dynbatch}), and unused environment scans are omitted. The minSR calculation exploits the physical-sector structure of Sec.~\ref{sec:small_o} and Hermitian symmetry, with the work distributed across GPUs. These changes reduce the update time to $5.69$~s.

M6 specializes Cholesky--QR to the fixed matrix shapes and uses adaptive orthogonalization, which decides for each sample whether a second pass is needed (Sec.~\ref{sec:dynbatch}), while retaining complex double-precision internal arithmetic. The QR time per \code{SL\_env} scan decreases from $0.078$~s to $0.025$~s. The complete update takes $5.33$~s, which still lags but is now close to the wall time of $3.6$~s reported in Ref.~\cite{gu2026spincharge} for the NQS fermion method~\cite{gu2026pareto}.

\begin{table*}[!tp]
\caption{GPU-time breakdown of one VMC update of the $8\times8$, $D=12$ Hofstadter Hubbard model on eight A100 GPUs for the stages of Table~\ref{tab:hubbard_opt}.
Group rows give the GPU time per call in seconds and the count gives the number of calls per update: three \code{SL\_env} right-environment scans and two one-column MCMC sweeps that propose only vertical hops.
Each kernel is attributed to the innermost operation that launched it, and the time of kernels overlapping on different streams is divided equally among them.
In M0, the three hopping rows split the time of one combined pass in proportion to the numbers of terms; from M1 on, the log-derivatives are formed in the vertical-hopping pass.
\code{minSR} is taken from the slowest GPU, and the other groups are averaged over the GPUs.
Others is the wall time minus the count-weighted GPU times.
A dash denotes a value within $0.001$~s of the last value shown to its left.}
\label{tab:hubbard_phases}
\centering
\small
\setlength{\tabcolsep}{4pt}
\begin{tabular*}{\textwidth}{@{}l@{\extracolsep{\fill}}rrrrrrrr@{}}
\toprule
Operation & Count & M0 & M1 & M2 & M3 & M4 & M5 & M6 \\
\scriptsize & & \scriptsize Ref.~\cite{gu2026spincharge} & \scriptsize JAX & \scriptsize CUDA & \scriptsize Traffic & \scriptsize Fusion & \scriptsize Active & \scriptsize QR \\
\midrule
\textbf{\code{SL\_env}} & $3$ & $\mathbf{1.674}$  & $\mathbf{0.643}$ & $\mathbf{7.174}$ & $\mathbf{3.314}$ & $\mathbf{0.934}$ & $\mathbf{0.479}$ & $\mathbf{0.400}$  \\
\quad \code{TE3}/\code{BE3} (\ref{eq:BE}) & & $0.870$  & $0.321$ & $4.040$ & $1.847$ & $0.417$ & $0.194$ & --  \\
\quad \code{chol\_QR} (\ref{eq:chol_XX}, \ref{eq:tri_solve}) & & $0.080$  & $0.078$ & $0.154$ & $0.125$ & -- & $0.078$ & $0.025$  \\
\quad \code{local\_env} (\ref{eq:bmps_local_env}) & & $0.471$  & $0.119$ & $2.679$ & $1.226$ & $0.274$ & $0.135$ & --  \\
\quad Random initialization & & $0.012$  & $0.001$ & $0.007$ & $0.005$ & $0.013$ & $0.008$ & --  \\
\quad Initial canonicalization & & $0.054$  & $0.050$ & $0.131$ & $0.076$ & -- & $0.047$ & $0.020$  \\
\quad Others & & $0.188$  & $0.074$ & $0.164$ & $0.034$ & $0.027$ & $0.016$ & --  \\
\midrule
\textbf{\code{MCMC}} & $2$ & $\mathbf{3.784}$  & $\mathbf{1.973}$ & $\mathbf{9.151}$ & $\mathbf{4.124}$ & $\mathbf{0.838}$ & $\mathbf{0.759}$ & $\mathbf{0.683}$  \\
\quad \code{LE} updates (\ref{eq:env}) & & $1.557$  & $0.572$ & $4.295$ & $1.975$ & $0.460$ & -- & $0.384$  \\
\quad \code{TE3}/\code{BE3} (\ref{eq:BE}) & & $0.408$  & $0.331$ & $1.593$ & $0.675$ & $0.126$ & $0.128$ & --  \\
\quad Hopping proposals (\ref{eq:LWR}) & & $0.929$  & $0.650$ & $3.262$ & $1.474$ & $0.252$ & $0.170$ & --  \\
\quad Physical slicing & & $0.731$  & $0.110$ & $0.000$ & -- & -- & -- & --  \\
\quad Others & & $0.159$  & $0.310$ & $0.000$ & -- & -- & -- & --  \\
\midrule
\textbf{\code{H\_loc} + \code{SL\_O}} & $1$ & $\mathbf{32.035}$  & $\mathbf{12.782}$ & $\mathbf{76.218}$ & $\mathbf{24.127}$ & $\mathbf{3.005}$ & $\mathbf{2.342}$ & \textbf{--}  \\
\quad \code{TE3}/\code{BE3} (\ref{eq:BE}) & & $0.646$  & $0.092$ & $1.570$ & $0.675$ & $0.127$ & $0.129$ & --  \\
\quad \code{TE4}/\code{BE4} (\ref{eq:BE4}) & & $4.347$  & $3.154$ & $17.762$ & $5.392$ & $0.627$ & $0.673$ & $0.676$  \\
\quad Vertical hopping (\ref{eq:LWR}) & & $9.222$  & $0.438$ & $3.268$ & $1.640$ & $0.246$ & $0.164$ & --  \\
\quad Horizontal hopping (\ref{eq:LWR_horizontal}) & & $9.222$  & $2.907$ & $17.625$ & $5.375$ & $0.628$ & $0.423$ & --  \\
\quad Diagonal hopping (\ref{eq:LWWR}) & & $8.070$  & $5.808$ & $35.180$ & $10.698$ & $1.211$ & $0.778$ & $0.775$  \\
\quad \code{hole} (\ref{eq:hole_def}) & & $0.483$  & $0.100$ & $0.775$ & $0.345$ & $0.165$ & $0.172$ & --  \\
\quad Physical slicing & &  & $0.136$ & $0.000$ & -- & -- & -- & --  \\
\quad Others & & $0.044$  & $0.145$ & $0.037$ & $0.001$ & -- & $0.003$ & --  \\
\midrule
\textbf{\code{minSR}} & $1$ & $\mathbf{2.035}$  & $\mathbf{1.887}$ & $\mathbf{0.477}$ & $\mathbf{0.440}$ & $\mathbf{0.433}$ & $\mathbf{0.178}$ & $\mathbf{0.194}$  \\
\quad \code{get\_T} (\ref{eq:minsr}) & & $1.360$  & $1.357$ & $0.363$ & $0.336$ & $0.334$ & $0.132$ & $0.130$  \\
\quad Cholesky factorization (\ref{eq:minsr}) & & $0.006$  & -- & -- & -- & -- & -- & --  \\
\quad Triangular solve (\ref{eq:minsr}) & & $0.001$  & -- & -- & -- & -- & -- & --  \\
\quad $O^\dag$ projection (\ref{eq:minsr}) & & $0.003$  & $0.000$ & $0.007$ & -- & -- & -- & --  \\
\quad GPU communication & & $0.455$  & $0.450$ & $0.098$ & $0.088$ & $0.082$ & $0.030$ & $0.049$  \\
\quad Others & & $0.211$  & $0.073$ & $0.001$ & -- & -- & -- & --  \\
\midrule
Others (per update) & $1$ & $0.40$  & $0.45$ & $1654.71$ & $0.40$ & $0.34$ & $0.21$ & $0.23$  \\
\midrule
\textbf{Complete VMC update} & $1$ & $\mathbf{47.06}$  & $\mathbf{21.00}$ & $\mathbf{1771.23}$ & $\mathbf{43.16}$ & $\mathbf{8.25}$ & $\mathbf{5.69}$ & $\mathbf{5.33}$  \\
\bottomrule
\end{tabular*}
\end{table*}

\begin{figure}[t]
\centering
\resizebox{\columnwidth}{!}{\input{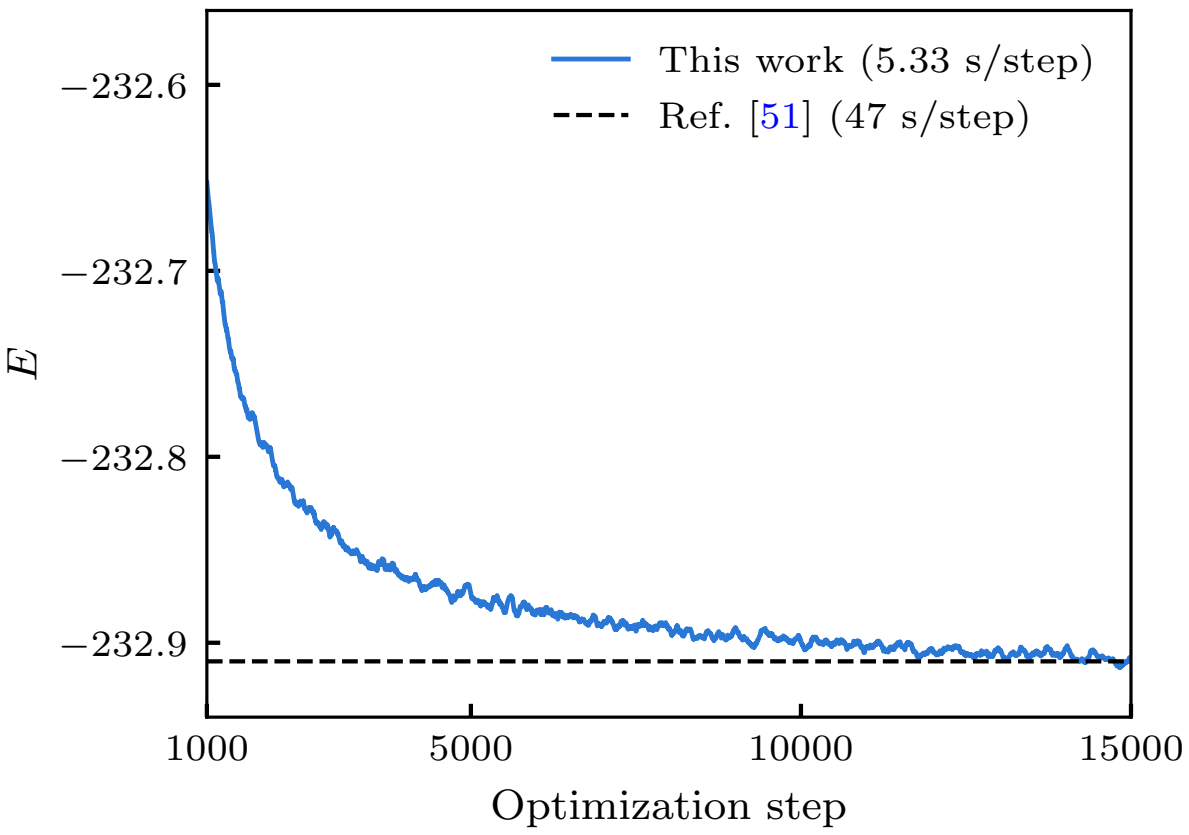}}
\caption{Real total energy $E$ during the PEPS optimization of the $8\times8$, $D=12$ Hofstadter Hubbard model in this work. The blue curve is a trailing $100$-update mean. The dashed line is the central value of the published PEPS energy $-232.91(1)$ from Supplementary Table~S1 of Ref.~\cite{gu2026spincharge}. The wall time per update of this work is that of the final implementation in Table~\ref{tab:hubbard_opt}.}
\label{fig:trihubbard_energy}
\end{figure}

Figure~\ref{fig:trihubbard_energy} shows the energy evolution during the low-precision PEPS optimization. The real total energy is $E=-232.9088\pm0.0096$, in agreement with the published PEPS reference $-232.91(1)$ in Ref.~\cite{gu2026spincharge}.

\subsection{Real-time dynamics of a bosonic fractional Chern insulator}
\label{sec:qhe_dynamics}

We next consider the real-time dynamics of the $12\times12$ bosonic fractional Chern insulator studied in Ref.~\cite{wu2026pepstvmc}.
The system is described by the hard-core bosonic Hofstadter Hamiltonian
\begin{equation}
H_0=-\sum_{\langle i,j\rangle}t_{ij}\,b_i^{\dagger}b_j+\mathrm{h.c.},
\label{eq:qhe_hamiltonian}
\end{equation}
where the hopping amplitudes $t_{ij}$ have unit magnitude and phases chosen such that a flux $\phi=\pi/2$ threads each plaquette, and the on-site occupations are restricted to $n_i=0,1$.
The calculation uses 15 bosons, chosen to approximate a bulk density of $1/8$ on the finite lattice.
To probe charge pumping, an additional time-dependent flux is threaded through the central plaquette via Peierls phases on the hopping terms and increased linearly from $0$ to $2\pi$ over a period $T_{\mathrm{flux}}=10$.
The hyperparameters of the calculation are listed in Table~\ref{tab:qhe_hyperparameters}.
At each RK stage, the walkers undergo the listed number of sampling sweeps, discarding the burn-in sweeps, and the remaining configurations are used to evaluate the local energy \code{H\_loc} and the log-derivatives \code{SL\_O}; the RK update is then obtained by solving the minSR equation.
\begin{table}[t]
\caption{Hyperparameters of the real-time dynamics calculation in Ref.~\cite{wu2026pepstvmc} and in this work. A dash indicates the same value as in Ref.~\cite{wu2026pepstvmc}.}
\label{tab:qhe_hyperparameters}
\centering
\small
\setlength{\tabcolsep}{4pt}
\begin{tabular*}{0.8\columnwidth}{@{}l@{\extracolsep{\fill}}cc@{}}
\toprule
& Ref.~\cite{wu2026pepstvmc} & This work \\
\midrule
Size & $12\times12$ & -- \\
Boson number & $15$ & -- \\
$D$ & $4$ & -- \\
$D'$ & $24$ & -- \\
$\Delta t$ & $0.01$ & -- \\
Batch size & $2048$ & -- \\
MC sweeps & $11$ & -- \\
MC burn & $1$ & -- \\
RK order & $4$ & -- \\
Data type & complex128 & complex64 \\
bMPS sweeps & $6$ & $2$ \\
\bottomrule
\end{tabular*}
\end{table}
\begin{figure}[t]
\centering
\resizebox{\columnwidth}{!}{\input{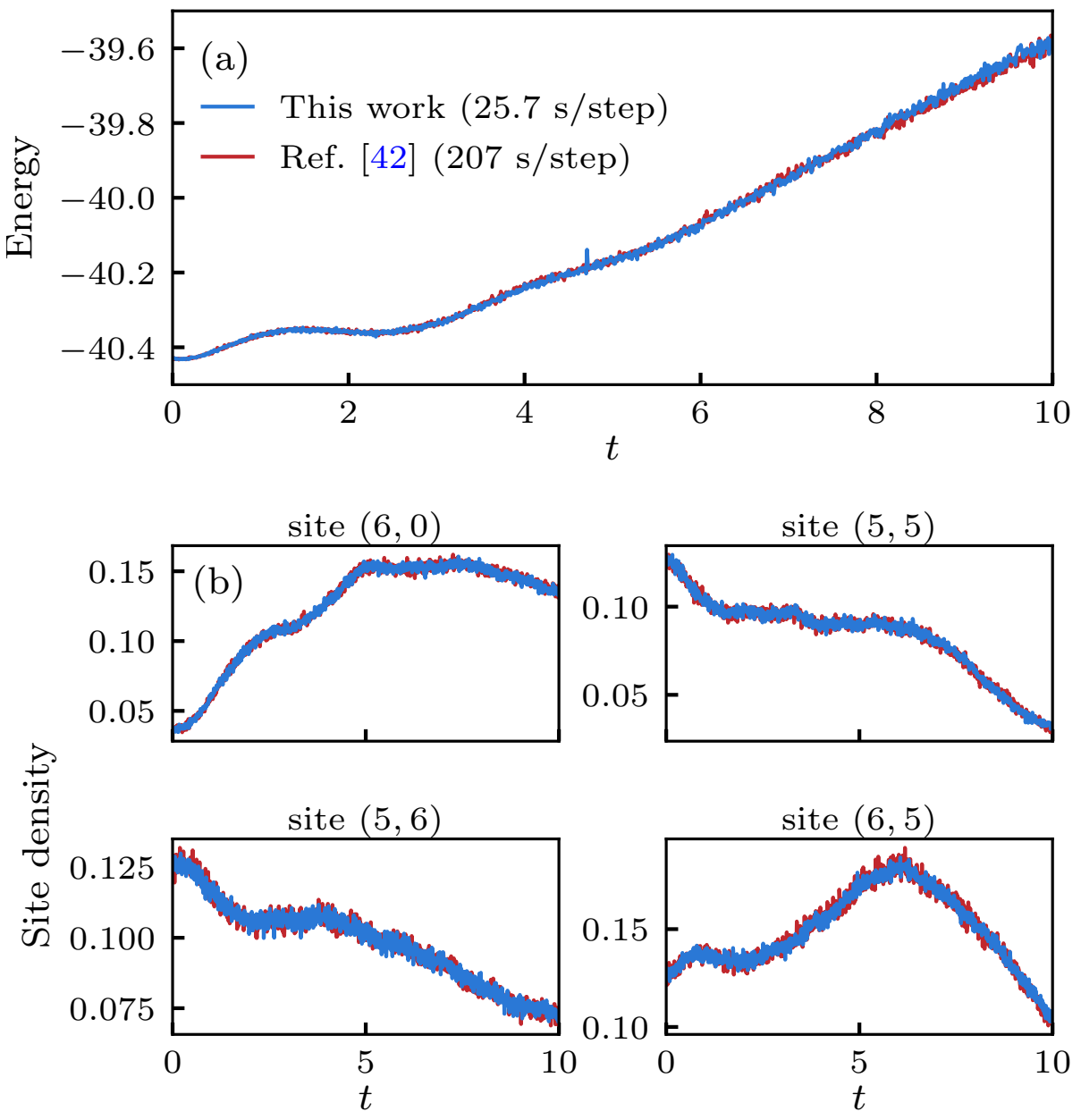}}
\caption{Real-time dynamics of the $12\times12$, $D=4$ bosonic fractional Chern insulator in a hard-core bosonic Hofstadter model.
(a) Energy and (b) densities at sites $(6,0)$, $(5,5)$, $(5,6)$, and $(6,5)$ obtained in this work (blue) and in Ref.~\cite{wu2026pepstvmc} (red).
This work uses the final implementation M8 of Table~\ref{tab:qhe_dynamics_phases}.
}
\label{fig:qhe_dynamics}
\end{figure}

For each milestone, we measure the median wall time of four RK4 updates on two NVIDIA H200 GPUs after four burn-in sweeps and one warm-up update.
For M0, we rerun the calculation of Ref.~\cite{wu2026pepstvmc} with the original code and settings (Table~\ref{tab:qhe_hyperparameters}). The rerun takes $204.10$~s per RK4 update, consistent with the $207$~s reported for the same hardware.
All later milestones use two-column sampling and local energy, complex64 storage with TF32 matrix multiplication, and complex128 Cholesky--QR and minSR.
With the GPU infrastructure of Sec.~\ref{sec:python}, including the parallel initialization of the random bMPS and the right-to-left burn-in sweep, the JAX implementation (M1) takes $51.95$~s per update, already $3.93\times$ faster than M0.

Starting from M1, we rewrite the calculation in native CUDA \code{C++} and optimize it in seven milestones: a literal translation (M2) followed by six rounds, each adding one kind of optimization on top of the previous one.
Table~\ref{tab:qhe_dynamics_phases} gives the wall time of each milestone and its breakdown into the operations of Sec.~\ref{sec:review}.
All milestones reproduce the energy trajectory of M1 within the Monte Carlo error.
\begin{table*}[!tp]
\caption{Wall times for $12\times12$, $D=4$ Hofstadter dynamics on two H200 GPUs. Counts are per RK4 update; times are mean GPU seconds per call in one warm RK stage, averaged over GPUs except for \code{minSR} (slower GPU). The last two rows give the residual and the median wall time over four updates, in seconds.
The 44 \code{SL\_env} calls include 40 measurement scans and one rebuild per stage, at MCMC startup in M0 and during reverse burn-in thereafter.
M0 and M1 use JAX name scopes for attribution and include XLA collectives in \code{minSR} communication. In M0, \code{LE} updates include three-column MCMC environments, and shared hopping times are split by term count.
A dash denotes a value within $0.001$~s of the last value shown to its left.}
\label{tab:qhe_dynamics_phases}
\centering
\small
\setlength{\tabcolsep}{2pt}
\begin{tabular*}{\textwidth}{@{}l@{\extracolsep{\fill}}r*{9}{M}@{}}
\toprule
Operation & Count & M0 & M1 & M2 & M3 & M4 & M5 & M6 & M7 & M8 \\
\scriptsize & & \scriptsize Rerun & \scriptsize JAX & \scriptsize CUDA & \scriptsize Traffic & \scriptsize Fusion & \scriptsize QR & \scriptsize TF32 & \scriptsize Zeros & \scriptsize Tuning \\
\midrule
\textbf{\code{SL\_env}} & $44$ & $\mathbf{1.117}$ & $\mathbf{0.207}$ & $\mathbf{0.449}$ & $\mathbf{0.225}$ & $\mathbf{0.212}$ & $\mathbf{0.131}$ & $\mathbf{0.093}$ & \textbf{--} & $\mathbf{0.087}$   \\
\quad \code{TE3}/\code{BE3} (\ref{eq:BE}) & & $0.276$ & $0.054$ & $0.174$ & $0.067$ & $0.057$ & -- & $0.035$ & -- & $0.033$   \\
\quad \code{chol\_QR} (\ref{eq:chol_XX}, \ref{eq:tri_solve}) & & $0.502$ & $0.065$ & $0.084$ & $0.070$ & -- & $0.017$ & -- & -- & --   \\
\quad \code{local\_env} (\ref{eq:bmps_local_env}) & & $0.187$ & $0.038$ & $0.116$ & $0.042$ & -- & -- & $0.027$ & -- & $0.023$   \\
\quad Initial canonicalization & & $0.092$ & $0.031$ & $0.051$ & $0.037$ & -- & $0.009$ & -- & -- & --   \\
\quad Others & & $0.059$ & $0.018$ & $0.024$ & $0.007$ & -- & $0.004$ & -- & -- & --   \\
\midrule
\textbf{\code{MCMC}} & $44$ & $\mathbf{1.891}$ & $\mathbf{0.502}$ & $\mathbf{1.317}$ & $\mathbf{0.579}$ & $\mathbf{0.490}$ & $\mathbf{0.408}$ & $\mathbf{0.331}$ & $\mathbf{0.277}$ & $\mathbf{0.234}$   \\
\quad \code{LE} updates (\ref{eq:env}) & & $0.972$ & $0.201$ & $0.449$ & $0.224$ & $0.212$ & $0.131$ & $0.093$ & -- & $0.087$   \\
\quad \code{TE3}/\code{BE3} (\ref{eq:BE}) & & & $0.034$ & $0.110$ & $0.043$ & $0.035$ & -- & $0.023$ & -- & --   \\
\quad \code{TE4}/\code{BE4} (\ref{eq:BE4}) & & $0.294$ & $0.134$ & $0.432$ & $0.177$ & $0.137$ & -- & $0.125$ & -- & $0.090$   \\
\quad Vertical hopping (\ref{eq:LWR}) & & $0.297$ & $0.028$ & $0.108$ & $0.042$ & $0.033$ & -- & $0.023$ & $0.009$ & --   \\
\quad Horizontal hopping (\ref{eq:LWR_horizontal}) & & $0.299$ & $0.072$ & $0.215$ & $0.088$ & $0.069$ & -- & $0.063$ & $0.022$ & --   \\
\quad Others & & $0.029$ & $0.032$ & $0.003$ & -- & -- & -- & -- & -- & --   \\
\midrule
\textbf{\code{H\_loc} + \code{SL\_O}} & $40$ & $\mathbf{1.022}$ & $\mathbf{0.303}$ & $\mathbf{0.916}$ & $\mathbf{0.371}$ & $\mathbf{0.295}$ & \textbf{--} & $\mathbf{0.255}$ & $\mathbf{0.200}$ & $\mathbf{0.163}$   \\
\quad \code{TE3}/\code{BE3} (\ref{eq:BE}) & & $0.070$ & $0.029$ & $0.110$ & $0.043$ & $0.035$ & -- & $0.024$ & -- & --   \\
\quad \code{TE4}/\code{BE4} (\ref{eq:BE4}) & & $0.298$ & $0.127$ & $0.432$ & $0.177$ & $0.137$ & -- & $0.125$ & -- & $0.090$   \\
\quad Vertical hopping (\ref{eq:LWR}) & & $0.302$ & $0.035$ & $0.108$ & $0.042$ & $0.033$ & -- & $0.023$ & $0.009$ & --   \\
\quad Horizontal hopping (\ref{eq:LWR_horizontal}) & & $0.304$ & $0.072$ & $0.215$ & $0.088$ & $0.069$ & -- & $0.063$ & $0.022$ & --   \\
\quad \code{hole} (\ref{eq:hole_def}) & & $0.033$ & $0.012$ & $0.049$ & $0.019$ & -- & -- & -- & -- & --   \\
\quad Others & & $0.015$ & $0.028$ & $0.002$ & -- & -- & -- & -- & -- & --   \\
\midrule
\textbf{\code{minSR}} & $4$ & $\mathbf{3.092}$ & $\mathbf{1.253}$ & $\mathbf{1.136}$ & $\mathbf{1.133}$ & \textbf{--} & $\mathbf{1.109}$ & $\mathbf{1.139}$ & $\mathbf{0.938}$ & $\mathbf{0.944}$   \\
\quad \code{get\_T} (\ref{eq:minsr}) & & $2.648$ & $0.685$ & $0.766$ & $0.772$ & $0.782$ & $0.778$ & $0.783$ & $0.620$ & $0.629$   \\
\quad Cholesky factorization (\ref{eq:minsr}) & & $0.281$ & $0.298$ & $0.301$ & -- & $0.282$ & $0.276$ & $0.289$ & $0.263$ & $0.260$   \\
\quad Triangular solve (\ref{eq:minsr}) & & $0.006$ & -- & -- & -- & -- & -- & -- & -- & --   \\
\quad GPU communication & & $0.092$ & $0.197$ & $0.051$ & $0.040$ & $0.052$ & $0.036$ & $0.048$ & $0.037$ & --   \\
\quad Others & & $0.064$ & $0.069$ & $0.013$ & -- & -- & -- & -- & -- & --   \\
\midrule
Others (per RK4 update) & $1$ & $18.52$ & $3.63$ & $2.24$ & $0.88$ & $0.90$ & $0.93$ & $0.73$ & $1.10$ & $1.20$   \\
\midrule
\textbf{Complete RK4 update} & $1$ & $\mathbf{204.10}$ & $\mathbf{51.95}$ & $\mathbf{121.13}$ & $\mathbf{55.60}$ & $\mathbf{48.13}$ & $\mathbf{40.88}$ & $\mathbf{34.14}$ & $\mathbf{29.19}$ & $\mathbf{25.65}$   \\
\bottomrule
\end{tabular*}
\end{table*}
M2 is a literal translation of M1.
Every contraction is a cuBLAS call, tensor permutations use a generic kernel that decodes each index by 64-bit division and remainder, Cholesky--QR uses a generic kernel, all hopping terms are evaluated on the full batch, and the minSR matrix is dense.
M2 takes $121.13$~s and is $2.3\times$ slower than M1, because XLA already fuses operations and plans memory, whereas the literal translation materializes every intermediate tensor and launches every small operation separately.

M3 removes data movement without changing any arithmetic.
Tensor permutations use exact 32-bit integer indexing and shared-memory tiled transposes, and the Cholesky--QR kernel packs its triangular factors to use less shared memory.
Operands are passed to cuBLAS as transposed or conjugated views instead of being copied, permutations of unit axes become free reshapes, and the contraction that absorbs the $R$ factor of Eq.~\ref{eq:qr} into the next boundary tensor is done as the batched matrix multiplication of Eq.~\ref{eq:absorb_R_slice}, without input and output permutations (Sec.~\ref{sec:layout}).
The projected column tensors $W$ are built once per gradient and reused, the hole contractions of Eq.~\ref{eq:hole} write directly into $O$, and inversions after the final compression sweep, whose results are never used, are skipped.
This reduces the update time to $55.60$~s, a $2.18\times$ gain that roughly halves all three tensor-network phases.

M4 fuses chains of contractions into single kernels that keep their intermediate tensors in shared memory (Sec.~\ref{sec:fusion}).
This covers the normalization, the bulk TE3/BE3 and local-environment chains of Eqs.~\ref{eq:BE} and~\ref{eq:bmps_local_env}, their boundary counterparts, and the middle contractions of the four-column chain of Eq.~\ref{eq:BE4}.
The arithmetic remains FP32 on ordinary CUDA cores.
M4 takes $48.13$~s and is the first milestone faster than M1.

M5 specializes Cholesky--QR, which dominates the boundary-MPS compression.
Fixed-shape kernels handle the $96\times24$ matrices in the bulk and the $64\times24$, $96\times16$, and $64\times16$ matrices at the boundaries, with triangular solves held in registers and performed in eight-column blocks.
The matrix $X^\dagger X$ of Eq.~\ref{eq:chol_XX} is formed on FP64 Tensor Cores (Sec.~\ref{sec:precision_cuda}), and the normalization and the reversal of $Q$ are absorbed into the QR kernel.
Both QR passes are in complex128, and the second pass is run only for the samples that need it\footnote{For the matrices $X$ of this calculation, captured from a production run, the condition number never exceeds $3\times10^5$, and an unshifted FP64 Cholesky--QR, $\epsilon=0$ in Eq.~\ref{eq:chol_XX}, already gives $\|Q^\dagger Q-I\|_F\le1.6\times10^{-7}$, the rounding error of the complex64 output; it is the regulator $\epsilon=10^{-12}$ that degrades a single pass to $10^{-5}$--$10^{-3}$. The kernel therefore runs one unshifted pass, forms $Q^\dagger Q$ on FP64 Tensor Cores, and runs the second pass only if $\|Q^\dagger Q-I\|_F\ge5\times10^{-8}$, falling back to the shifted pass if a pivot fails; the kernel uses the triangular factor internally but does not return $R$ to the compression sweep. The second pass is needed for $1.5\times10^{-4}$ of the matrices, the shifted fallback never occurs, and the resulting $Q$ agrees with that of the two-pass kernel to $10^{-8}$.}.
Because each sample is handled by its own thread block, a skipped pass is work that is actually saved (Sec.~\ref{sec:dynbatch}).
The gain, to $40.88$~s, appears in \code{MCMC} and \code{SL\_env}, where the compression is performed.

M6 moves the fused environment kernels of M4 onto TF32 Tensor Cores, using \code{mma} instructions that multiply $16\times8$ by $8\times8$ tiles (Sec.~\ref{sec:traffic}).
Their complex64 inputs carry FP32 precision, and TF32 inputs with FP32 accumulation match the precision of the cuBLAS calls already used since M1.
As noted in Sec.~\ref{sec:precision_cuda}, the block tiling must be adapted to the wider TF32 tile: each thread block computes 12 of the 24 output slices of the boundary bond, instead of the 4 that suit FP64 Tensor Cores.
This reduces the update time to $34.14$~s, with the gain spread over all three environment-building phases.

M7 skips hopping proposals between equally occupied sites. In both \code{H\_loc} and MCMC, the fused kernels read active sample indices directly and accept the reduced batch size $N_r$ at run time, avoiding gathers and recompilation (Secs.~\ref{subsec:reduced_hopping} and~\ref{sec:dynbatch}). To form the minSR matrix, M7 uses the small-$o$ structure of Sec.~\ref{sec:small_o}: at each site, only samples occupying a given physical slice contribute to that slice's matrix product. M7 takes $29.19$~s.

M8 tunes the kernels without changing the algorithm or precision. It rearranges shared-memory layouts to avoid bank conflicts in TF32 kernels, specializes the middle contractions of the four-column chain, reuses reciprocals during normalization, and skips sample selection for sites where almost all samples contribute to the minSR matrix.
The final implementation completes one RK4 update in $25.65$~s, a speedup of $2.03\times$ over the JAX implementation M1 and $7.96\times$ over the rerun M0. The speedup over the published $207$~s~\cite{wu2026pepstvmc} is $8.1\times$.

Table~\ref{tab:qhe_dynamics_phases} shows where each round saves time: Cholesky--QR and initial canonicalization in M5, environment contractions in M6, hopping and \code{get\_T} in M7, and TE4/BE4 contractions in M8.

Using the final implementation, we evolve the state to $t=10$, completing one flux-insertion cycle with 1000 RK4 updates.
The reduced single precision does not affect the accuracy of the PEPS-tVMC simulation, as shown in Fig.~\ref{fig:qhe_dynamics}.

\subsection{Ground state of the \texorpdfstring{$J_1$-$J_2$}{J1-J2} Heisenberg model}
\label{sec:j1j2}
\begin{figure}[!tp]
\centering
\resizebox{\columnwidth}{!}{\input{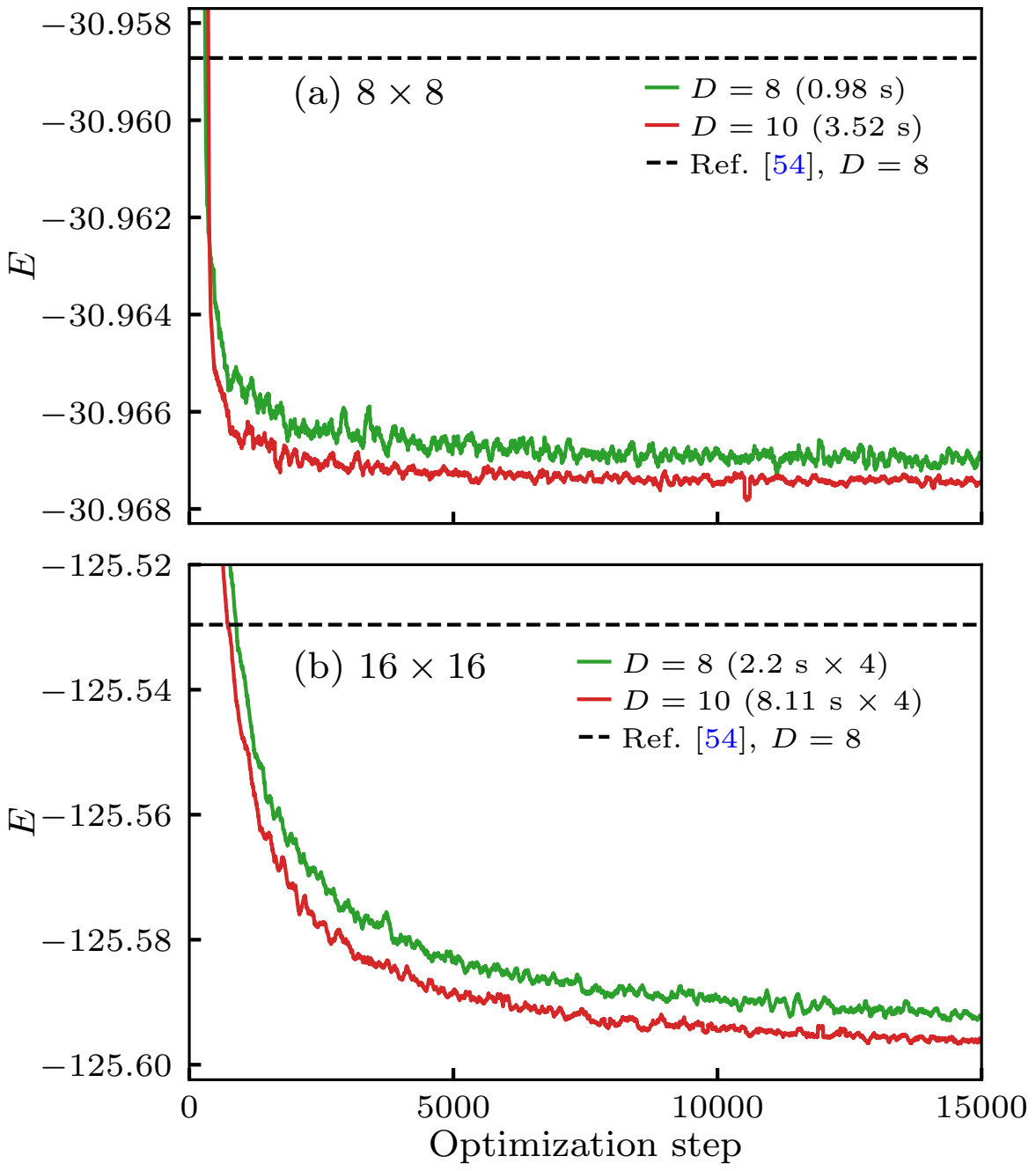}}
\caption{Ground-state optimization of the \jj Heisenberg model with $J_1=1$ and $J_2=0.5$ and open boundaries.
Total energy $E$ (100-step running mean) for (a) $8\times8$ and (b) $16\times16$ lattices.
The dashed lines indicate the $D=8$ PEPS energies reported in Table~S1 of the Supplemental Material of Ref.~\cite{liu2018gapless}, converted to total energies.
The wall times in parentheses in the legends are per VMC step, on one H200 GPU for $8\times8$ and on four ($\times 4$) for $16\times16$.}
\label{fig:j1j2_energy}
\end{figure}

\begin{table*}[!tp]
\caption{GPU-time breakdown of one VMC update of the $8\times8$, $D=8$ \jj Heisenberg model ($J_1=1$, $J_2=0.5$) on one H200 GPU for the milestones M0--M9 of Sec.~\ref{sec:j1j2}, with the parameters given there. M0 is pure JAX and M1 a literal CUDA translation.
Group and sub-operation rows give the GPU time per call in seconds, and the count gives the number of calls per update. The three \code{SL\_env} scans include the two right-environment rebuilds inside MCMC and the measurement rebuild, which are excluded from the two one-column MCMC passes (rotated and original frames). Hopping proposals cover the horizontal and vertical bonds through these two frames. \code{LE} updates contain their complete boundary-MPS compressions, and \code{SL\_O} is extracted from the local-energy pass.
Each kernel is attributed exclusively to the innermost operation that launched it (NVTX ranges for CUDA, named scopes for JAX). Each column profiles the second update from a common initial state; the complete update is the unprofiled median of updates two to four. The residual is the wall time minus the GPU group totals and can be negative because the two are measured separately.
A dash denotes a value within $0.001$~s of the last value shown to its left.}
\label{tab:j1j2_phases}
\centering\scriptsize\setlength{\tabcolsep}{1.6pt}
\begin{tabular*}{\textwidth}{@{}l@{\extracolsep{\fill}}r*{10}{M}@{}}
\toprule
Operation & Count & M0 & M1 & M2 & M3 & M4 & M5 & M6 & M7 & M8 & M9 \\
& & {\scriptsize JAX} & {\scriptsize CUDA} & {\scriptsize Layout} & {\scriptsize TC} & {\scriptsize QR} & {\scriptsize Sampler} & {\scriptsize Dataflow} & {\scriptsize Tuning} & {\scriptsize Final} & {\scriptsize Exec.} \\
\midrule
\textbf{\code{SL\_env}} & $3$ & $\mathbf{0.376}$ & $\mathbf{1.062}$ & $\mathbf{0.659}$ & $\mathbf{0.289}$ & $\mathbf{0.168}$ & $\mathbf{0.141}$ & $\mathbf{0.119}$ & $\mathbf{0.100}$ & $\mathbf{0.097}$ & $\mathbf{0.093}$ \\
\quad \code{TE3}/\code{BE3} (\ref{eq:BE}) & & $0.135$ & $0.526$ & $0.237$ & $0.074$ & $0.058$ & $0.054$ & $0.046$ & $0.041$ & -- & $0.038$ \\
\quad \code{chol\_QR} (\ref{eq:chol_XX}, \ref{eq:tri_solve}) & & $0.082$ & $0.089$ & -- & $0.085$ & $0.029$ & -- & $0.025$ & $0.018$ & -- & -- \\
\quad \code{local\_env} (\ref{eq:bmps_local_env}) & & $0.088$ & $0.334$ & $0.231$ & $0.047$ & $0.032$ & -- & -- & $0.027$ & -- & $0.025$ \\
\quad Random initialization & & $0.002$ & -- & -- & -- & -- & -- & -- & -- & $0.000$ & -- \\
\quad Initial canonicalization & & $0.041$ & $0.086$ & $0.074$ & -- & $0.040$ & $0.019$ & $0.012$ & $0.009$ & -- & -- \\
\quad Others & & $0.028$ & $0.025$ & -- & $0.008$ & -- & $0.006$ & $0.003$ & -- & -- & -- \\
\midrule
\textbf{\code{MCMC}} & $2$ & $\mathbf{0.528}$ & $\mathbf{1.702}$ & $\mathbf{0.959}$ & $\mathbf{0.399}$ & $\mathbf{0.256}$ & $\mathbf{0.200}$ & $\mathbf{0.171}$ & $\mathbf{0.147}$ & $\mathbf{0.144}$ & $\mathbf{0.138}$ \\
\quad \code{LE} updates (\ref{eq:env}) & & $0.359$ & $1.073$ & $0.662$ & $0.293$ & $0.172$ & $0.142$ & $0.119$ & $0.100$ & $0.098$ & $0.093$ \\
\quad \code{TE3}/\code{BE3} (\ref{eq:BE}) & & $0.079$ & $0.316$ & $0.145$ & $0.055$ & $0.044$ & $0.034$ & $0.031$ & $0.028$ & $0.027$ & -- \\
\quad Hopping proposals (\ref{eq:LWR}) & & $0.060$ & $0.312$ & $0.151$ & $0.051$ & $0.040$ & $0.023$ & $0.021$ & $0.019$ & -- & -- \\
\quad Others & & $0.030$ & $0.000$ & -- & -- & -- & -- & -- & -- & -- & -- \\
\midrule
\textbf{\code{H\_loc}} & $1$ & $\mathbf{0.882}$ & $\mathbf{9.322}$ & $\mathbf{6.652}$ & $\mathbf{0.655}$ & $\mathbf{0.653}$ & $\mathbf{0.457}$ & $\mathbf{0.453}$ & $\mathbf{0.370}$ & $\mathbf{0.354}$ & $\mathbf{0.352}$ \\
\quad \code{TE3}/\code{BE3} (\ref{eq:BE}) & & $0.036$ & $0.199$ & $0.128$ & $0.040$ & -- & $0.014$ & -- & -- & -- & -- \\
\quad \code{TE4}/\code{BE4} (\ref{eq:BE4}) & & $0.273$ & $3.243$ & $2.325$ & $0.189$ & -- & $0.186$ & $0.185$ & $0.151$ & $0.136$ & -- \\
\quad Vertical hopping (\ref{eq:LWR}) & & $0.035$ & $0.602$ & $0.411$ & $0.140$ & $0.139$ & $0.036$ & -- & $0.030$ & $0.029$ & -- \\
\quad Horizontal hopping (\ref{eq:LWR_horizontal}) & & $0.150$ & $1.615$ & $1.156$ & $0.082$ & -- & $0.058$ & -- & $0.036$ & -- & -- \\
\quad Diagonal hopping (\ref{eq:LWWR}) & & $0.348$ & $3.657$ & $2.627$ & $0.197$ & -- & $0.161$ & -- & $0.139$ & -- & -- \\
\quad Others & & $0.040$ & $0.006$ & -- & -- & -- & $0.001$ & -- & -- & -- & -- \\
\midrule
\textbf{\code{SL\_O}} & $1$ & $\mathbf{0.015}$ & $\mathbf{0.203}$ & $\mathbf{0.120}$ & $\mathbf{0.072}$ & \textbf{--} & \textbf{--} & $\mathbf{0.013}$ & \textbf{--} & \textbf{--} & \textbf{--} \\
\quad \code{hole} (\ref{eq:hole_def}) & & $0.015$ & $0.203$ & $0.120$ & $0.072$ & -- & -- & $0.013$ & -- & -- & -- \\
\midrule
\textbf{\code{minSR}} & $1$ & $\mathbf{0.090}$ & $\mathbf{0.059}$ & \textbf{--} & \textbf{--} & \textbf{--} & \textbf{--} & \textbf{--} & $\mathbf{0.039}$ & $\mathbf{0.037}$ & $\mathbf{0.032}$ \\
\quad $O_\theta$ assembly & & $0.043$ & $0.009$ & -- & $0.010$ & -- & -- & -- & -- & $0.008$ & $0.003$ \\
\quad \code{get\_T} (\ref{eq:minsr}) & & $0.042$ & -- & -- & -- & -- & -- & -- & $0.021$ & -- & -- \\
\quad Cholesky factorization (\ref{eq:minsr}) & & $0.002$ & $0.004$ & -- & -- & -- & -- & -- & -- & -- & -- \\
\quad Triangular solve (\ref{eq:minsr}) & & $0.001$ & -- & -- & -- & -- & -- & -- & -- & -- & -- \\
\quad Backprojection (\ref{eq:minsr}) & & $0.003$ & -- & -- & -- & -- & -- & -- & -- & -- & -- \\
\midrule
Residual (per update) & $1$ & $0.073$ & $-0.344$ & $0.097$ & $0.033$ & $0.017$ & $0.011$ & $0.015$ & $0.017$ & $0.014$ & $0.018$ \\
\midrule
\textbf{Complete VMC update} & $1$ & $\mathbf{3.24}$ & $\mathbf{15.83}$ & $\mathbf{10.82}$ & $\mathbf{2.48}$ & $\mathbf{1.82}$ & $\mathbf{1.42}$ & $\mathbf{1.24}$ & $\mathbf{1.03}$ & $\mathbf{1.00}$ & $\mathbf{0.97}$ \\
\bottomrule
\end{tabular*}
\end{table*}

\begin{table*}[!tp]
\caption{
GPU-time breakdown of one $8\times8$, $D=8$ \jj update, with the parameters, counts, and units of Table~\ref{tab:j1j2_phases}. The first four columns use M9, with GEMMul8~\cite{gemmul8} emulating FP64 for \code{get\_T} on the RTX PRO 6000 and H800 (Sec.~\ref{sec:ozaki}). The BW1000 uses an independent HIP~\texttt{C++} port and the V100s use a Volta backend with a sharded batch.
In \code{H\_loc}, compare \code{TE3}/\code{BE3} and vertical hopping as a sum: M9 counts the bottom-environment recurrence in vertical hopping, whereas HIP and the JAX baseline in Table~\ref{tab:j1j2_phases} count it in \code{TE3}/\code{BE3}.}
\label{tab:j1j2_cards}
\centering\scriptsize\setlength{\tabcolsep}{1.6pt}
\begin{tabular*}{\textwidth}{@{}l@{\extracolsep{\fill}}r*{8}{M}@{\hspace{1em}}}
\toprule
Operation & Count & H200 & PRO6000 & H800 & A100 & BW1000 & V100 $\times 1$ & V100 $\times 4$ & V100 $\times 8$ \\
\textbf{\code{SL\_env}} & $3$ & $\mathbf{0.093}$ & $\mathbf{0.119}$ & $\mathbf{0.155}$ & $\mathbf{0.204}$ & $\mathbf{0.256}$ & $\mathbf{0.618}$ & $\mathbf{0.165}$ & $\mathbf{0.091}$ \\
\quad \code{TE3}/\code{BE3} (\ref{eq:BE}) & & $0.038$ & $0.038$ & $0.050$ & $0.085$ & $0.070$ & $0.286$ & $0.075$ & $0.041$ \\
\quad \code{chol\_QR} (\ref{eq:chol_XX}, \ref{eq:tri_solve}) & & $0.018$ & $0.034$ & $0.043$ & $0.034$ & $0.056$ & $0.084$ & $0.024$ & $0.014$ \\
\quad \code{local\_env} (\ref{eq:bmps_local_env}) & & $0.025$ & $0.027$ & $0.033$ & $0.061$ & $0.055$ & $0.190$ & $0.050$ & $0.028$ \\
\quad Random initialization & &  &  &  &  & $0.005$ &  &  &  \\
\quad Initial canonicalization & & $0.009$ & $0.017$ & $0.024$ & $0.018$ & $0.051$ & $0.041$ & $0.011$ & $0.006$ \\
\quad Others & & $0.003$ & $0.003$ & $0.005$ & $0.007$ & $0.019$ & $0.017$ & $0.005$ & $0.002$ \\
\midrule
\textbf{\code{MCMC}} & $2$ & $\mathbf{0.138}$ & $\mathbf{0.163}$ & $\mathbf{0.217}$ & $\mathbf{0.283}$ & $\mathbf{0.345}$ & $\mathbf{0.894}$ & $\mathbf{0.241}$ & $\mathbf{0.134}$ \\
\quad \code{LE} updates (\ref{eq:env}) & & $0.093$ & $0.120$ & $0.156$ & $0.193$ & $0.257$ & $0.620$ & $0.165$ & $0.091$ \\
\quad \code{TE3}/\code{BE3} (\ref{eq:BE}) & & $0.026$ & $0.025$ & $0.035$ & $0.052$ & $0.055$ & $0.163$ & $0.044$ & $0.024$ \\
\quad Hopping proposals (\ref{eq:LWR}) & & $0.019$ & $0.018$ & $0.026$ & $0.037$ & $0.032$ & $0.111$ & $0.031$ & $0.018$ \\
\quad Others & &  &  &  & $0.001$ & $0.001$ &  &  &  \\
\midrule
\textbf{\code{H\_loc}} & $1$ & $\mathbf{0.352}$ & $\mathbf{0.266}$ & $\mathbf{0.469}$ & $\mathbf{0.605}$ & $\mathbf{0.705}$ & $\mathbf{1.662}$ & $\mathbf{0.438}$ & $\mathbf{0.244}$ \\
\quad \code{TE3}/\code{BE3} (\ref{eq:BE}) & & $0.012$ & $0.012$ & $0.016$ & $0.021$ & $0.056$ & $0.065$ & $0.017$ & $0.010$ \\
\quad \code{TE4}/\code{BE4} (\ref{eq:BE4}) & & $0.135$ & $0.103$ & $0.182$ & $0.231$ & $0.285$ & $0.656$ & $0.167$ & $0.090$ \\
\quad Vertical hopping (\ref{eq:LWR}) & & $0.029$ & $0.031$ & $0.038$ & $0.051$ & $0.029$ & $0.140$ & $0.039$ & $0.022$ \\
\quad Horizontal hopping (\ref{eq:LWR_horizontal}) & & $0.036$ & $0.025$ & $0.048$ & $0.062$ & $0.073$ & $0.162$ & $0.044$ & $0.025$ \\
\quad Diagonal hopping (\ref{eq:LWWR}) & & $0.139$ & $0.096$ & $0.185$ & $0.238$ & $0.260$ & $0.637$ & $0.170$ & $0.096$ \\
\quad Others & & $0.001$ & $0.001$ & $0.001$ & $0.001$ & $0.002$ & $0.001$ & $0.001$ &  \\
\midrule
\textbf{\code{SL\_O}} & $1$ & $\mathbf{0.013}$ & $\mathbf{0.017}$ & $\mathbf{0.017}$ & $\mathbf{0.024}$ & $\mathbf{0.034}$ & $\mathbf{0.076}$ & $\mathbf{0.020}$ & $\mathbf{0.011}$ \\
\quad \code{hole} (\ref{eq:hole_def}) & & $0.013$ & $0.017$ & $0.017$ & $0.024$ & $0.034$ & $0.076$ & $0.020$ & $0.011$ \\
\midrule
\textbf{\code{minSR}} & $1$ & $\mathbf{0.032}$ & $\mathbf{0.088}$ & $\mathbf{0.083}$ & $\mathbf{0.092}$ & $\mathbf{0.118}$ & $\mathbf{0.352}$ & $\mathbf{0.071}$ & $\mathbf{0.040}$ \\
\quad $O_\theta$ assembly & & $0.003$ & $0.007$ & $0.007$ & $0.005$ & $0.005$ & $0.008$ & $0.007$ & $0.004$ \\
\quad \code{get\_T} (\ref{eq:minsr}) & & $0.021$ & $0.032$ & $0.022$ & $0.073$ & $0.077$ & $0.321$ & $0.050$ & $0.024$ \\
\quad Cholesky factorization (\ref{eq:minsr}) & & $0.004$ & $0.027$ & $0.047$ & $0.007$ & $0.021$ & $0.010$ & $0.010$ & $0.010$ \\
\quad Triangular solve (\ref{eq:minsr}) & & $0.001$ & $0.001$ & $0.001$ & $0.001$ & $0.001$ & $0.001$ & $0.001$ & $0.001$ \\
\quad Backprojection (\ref{eq:minsr}) & & $0.002$ & $0.021$ & $0.006$ & $0.006$ & $0.013$ & $0.012$ & $0.003$ & $0.002$ \\
\midrule
\textbf{NCCL communication} & $1$ &  &  &  &  &  &  & $\mathbf{0.012}$ & $\mathbf{0.010}$ \\
\quad AllReduce &  &  &  &  &  &  &  & $0.008$ & $0.005$ \\
\quad SendRecv &  &  &  &  &  &  &  & $0.004$ & $0.005$ \\
\midrule
Residual (per update) & $1$ & $0.018$ & $0.018$ & $0.018$ & $-0.031$ & $0.017$ & $0.000$ & $0.006$ & $0.011$ \\
\midrule
\textbf{Complete VMC update} & $1$ & $\mathbf{0.97}$ & $\mathbf{1.07}$ & $\mathbf{1.49}$ & $\mathbf{1.87}$ & $\mathbf{2.33}$ & $\mathbf{5.73}$ & $\mathbf{1.52}$ & $\mathbf{0.86}$ \\
\bottomrule
\end{tabular*}
\end{table*}

We finally consider the ground state of the square-lattice $J_1$-$J_2$ Heisenberg model with open boundary conditions~(OBC) at $J_1=1$ and $J_2=0.5$.
Figure~\ref{fig:j1j2_energy}(a) and (b) show the results for the $8\times 8$ and $16\times 16$ systems, respectively.
In both calculations, the boundary-MPS bond dimension is $D'=3D$, the PEPS has $C_4$ symmetry imposed by parameter sharing (Sec.~\ref{sec:python}), and each optimization step uses $4096$ samples.
The $8\times8$, $D=8$ curve is a complete $15000$-update run of the final implementation M9 from a random uniform initial state.
Its mean energy over the last $1000$ updates is $-30.96683$, close to the value $-30.96716$ of our earlier JAX run; the two runs differ in their random numbers, initial boundary MPS, and local-energy precision, so their curves agree only approximately.
For the $8\times8$ lattice, our $D=8$ energy is lower than the earlier $D=8$ TNS-VMC result of $-30.95872$~\cite{liu2018gapless}.
This improvement may partly result from our use of a larger number of Monte Carlo samples.
Sharing parameters under $C_4$ symmetry also combines derivative contributions from symmetry-related sites and may improve the optimization landscape.
The choice of optimizer may also contribute to the improvement: we use SR, whereas the previous calculation used sign-based gradient descent.

In the $8\times8$, $D=8$ production run, one update of M9 takes $0.98$~s (median over all updates after the first; the mean and the median of the last $1000$ updates are also $0.98$~s), $3.9\times$ faster than the $3.8$~s per update of the earlier JAX run.
As discussed in Sec.~\ref{subsec:reduced_hopping}, the JAX run recompiles for every new reduced batch size; native CUDA handles this data-dependent work without recompilation (Sec.~\ref{sec:dynbatch}).

Table~\ref{tab:j1j2_phases} breaks down one update for each milestone M0--M9 on one H200 GPU.
These timings are short benchmarks from a common initial state, separate from the production runs above, which is why M9 takes $0.97$~s and M0, the JAX implementation, $3.24$~s here.
All milestones use $D'=24$, $N_b=4096$, four burn-in sweeps at the start and none per update, two boundary-MPS sweeps, two-column local energy, one-column sampling, $C_4$-symmetric minSR with a regularization of $0.01$, and $\Delta t=0.05$.
Sampling comprises two one-column passes in the rotated and original frames.
The boundary-MPS compression and sampling use FP32 storage and TF32 contractions, the local energy uses FP16, and both Cholesky--QR passes and minSR remain FP64.
M1 is a literal translation into CUDA library calls and is slower than M0 ($15.83$ versus $3.24$~s), because of its intermediate transpositions and separate matrix products.
M2 reduces data movement (Sec.~\ref{sec:layout}, $10.82$~s), and M3 fuses the chains of environment contractions on FP16 and TF32 Tensor Cores (Sec.~\ref{sec:fusion}), the largest single gain, to $2.48$~s.
M4 tunes the operand loads and tiles of the QR and TF32 kernels (Secs.~\ref{sec:traffic} and \ref{sec:precision_cuda}, $1.82$~s), and M5 skips walkers for which a hop is not allowed (Sec.~\ref{sec:dynbatch}) and initializes the random boundary MPS in parallel ($1.42$~s).
M6--M9 are further kernel fusion and tuning, including fused hole contractions of Eq.~\ref{eq:hole_def} and a minSR matrix formed only on one triangle, and bring the update to $1.24$, $1.03$, $1.00$, and $0.97$~s.

The native loop is dominated by GPU work.
The three \code{SL\_env} scans include both right-environment rebuilds inside MCMC and the measurement rebuild; these are excluded from the two MCMC calls.
\code{LE} updates retain their complete boundary-MPS compressions, and \code{SL\_O} is extracted from the energy pass without a second derivative scan.
Table~\ref{tab:j1j2_cards} compares the same update across six accelerator models. We run M9 on the H200, RTX PRO 6000, H800, and A100, and an independent HIP~\texttt{C++} port on the Hygon BW1000. The H200 column reproduces the M9 timings in Table~\ref{tab:j1j2_phases}.
On the V100, a separate Volta backend distributes the batch across cards. Relative to one V100, we obtain speedups of $3.76\times$ on four cards and $6.70\times$ on eight.

\section{Conclusion and outlook}
\label{sec:conclusion}
We have shown that tensor-network VMC can use GPUs efficiently.
At the Python level (Sec.~\ref{sec:python}), the practices are mostly algorithmic: Cholesky--QR in place of Householder QR, parallel initialization of the random boundary MPS and a mirrored burn-in sweep, the small-$o$ representation that reduces log-derivative storage in minSR by a factor of $d$, mixed precision with double precision kept only where it is needed, the emulation of FP64 matrix multiplication with INT8 compute through CRT, reduced hopping batches, dense $\Z_2$-sparse arrays with one implicit parity leg, and lattice symmetry through parameter sharing.
At the CUDA level (Sec.~\ref{sec:cuda}), AI agents make it practical for a small research group to write kernels specialized to the shapes, precisions, and data-dependent work of PEPS-VMC, through kernel fusion, memory layout, data movement within kernels, fine-grained precision, dynamic shapes, and execution control on the host.

These practices bring PEPS-VMC close to neural quantum states in wall time at the studied system sizes.
For the $8\times8$ Hofstadter Hubbard model, the time per VMC step decreases from $47$~s to $5.33$~s on eight A100 GPUs, close to the $3.6$~s of the NQS fermion method~\cite{gu2026pareto} on the same hardware.
For the real-time dynamics of the $12\times12$ bosonic fractional Chern insulator, the time per RK4 update decreases from $207$~s to $25.7$~s on two H200 GPUs, without affecting the accuracy of the dynamics.
For the \jj model with $J_2=0.5$ and open boundaries, one VMC step takes $0.98$~s on one H200 GPU for $8\times8$ and $2.2$~s on four for $16\times16$, and the $8\times8$ energy at $D=8$ is lower than the earlier $D=8$ TNS-VMC result~\cite{liu2018gapless}.
At fixed bond dimensions, sample size, and number of sweeps, the cost of a PEPS-VMC update scales as $O(N)$ with the number of sites, compared with the superlinear scaling of several widely used NQS architectures. With improved GPU utilization, we expect this scaling advantage and the stability of real-time evolution~\cite{wu2026pepstvmc} to become increasingly important in larger calculations.

The milestones also show where the gains come from.
A literal CUDA translation of an optimized JAX code is slower than the JAX code, by a factor of $2.3$ for the fractional Chern insulator and by almost two orders of magnitude for the Hubbard model, because XLA already fuses operations and manages memory.
The gains come instead from what a compiler of static array programs does not do: kernels designed for fixed tensor shapes, intermediate tensors kept on chip, precision chosen separately for storage and arithmetic, and work skipped according to the sampled configurations.
None of them changes the variational algorithm, and every milestone reproduces the physical results of its starting point.

Because these optimizations act on individual subroutines, they carry over directly to related calculations, such as imaginary-time evolution at finite temperature and spectral functions from real-time dynamics, and they can be improved independently of one another.
We hope that they help make tensor-network VMC a routine tool for strongly correlated lattice systems in two dimensions.

\begin{acknowledgments}
Y.W. acknowledges support from the Chinese Academy of Sciences (CAS) under Grant No. YSBR-150 and a start-up grant from IOP-CAS.
This work was partly supported by the National Natural Science Foundation of China (Grant No. 12488201) and the National Key Research and Development Program of China (2021ZD0301800).
The Python implementations are available in TensorMC~\cite{wu2026tensormc} at \url{https://yantaow.github.io/tensormc/}.
\end{acknowledgments}

\bibliography{tech_drafts/infra_refs,ref}
\end{document}